\documentclass[11pt,letterpaper,reqno]{amsart}
\usepackage[T1]{fontenc}
\usepackage{lmodern,amssymb}
\usepackage[textwidth=6.10in,textheight=8.78in,top=1.12in,
            hcentering,headheight=14pt,headsep=21pt,footskip=28pt]{geometry}
\usepackage{microtype,booktabs,enumitem,needspace,tikz}
\usepackage[hidelinks,bookmarksnumbered,pdfdisplaydoctitle]{hyperref}
\newcommand{\authorname}{Mehmet Kerem Turkcan}
\newcommand{\authoremail}{mkt2126@columbia.edu}
\newcommand{\archiveinfo}{\emph{Lean formalization of sorting \(X+Y\) on the real RAM}, version 1.3.0, \href{https://doi.org/10.5281/zenodo.25222111}{\texttt{10.5281/zenodo.25222111}}}

\hypersetup{
  pdftitle={Sorting X+Y in sublogarithmic time per output on the real RAM},
  pdfauthor={\authorname},
  pdfsubject={Data structures and algorithms},
  pdfkeywords={sorting, pairwise sums, real RAM, predecessor search, Lean 4}
}

\newtheorem{theorem}{Theorem}[section]
\newtheorem{lemma}[theorem]{Lemma}
\newtheorem{proposition}[theorem]{Proposition}
\newtheorem{corollary}[theorem]{Corollary}

\AddToHook{cmd/normalsize/after}{
  \setlength{\abovedisplayskip}{8pt plus 3pt minus 3pt}
  \setlength{\belowdisplayskip}{8pt plus 3pt minus 3pt}
  \setlength{\abovedisplayshortskip}{2pt plus 2pt}
  \setlength{\belowdisplayshortskip}{5pt plus 2pt minus 2pt}
}
\setlist{topsep=4pt,itemsep=3pt,parsep=0pt,leftmargin=*}
\definecolor{ink}{gray}{0}
\definecolor{quiet}{gray}{.28}
\definecolor{accent}{gray}{.10}
\definecolor{detail}{gray}{0}
\newcommand{\code}[1]{{\small\ttfamily\upshape #1}}

\makeatletter
\renewcommand{\@settitle}{
  \topskip=21pt
  \begingroup\centering
  \fontsize{18}{22}\selectfont\bfseries\boldmath
  \@title\par
  \endgroup
  \vspace{16pt}
}
\renewcommand{\@setauthors}{
  \begingroup\centering
  \textls[55]{\textsc{\authors}}\par
  \vspace{3pt}
  {\small\href{mailto:\authoremail}{\texttt{\authoremail}}\par}
  \endgroup
}
\renewcommand{\section}{\@startsection{section}{1}{0pt}
  {14pt plus 4pt minus 2pt}{8pt plus 1pt}
  {\normalfont\large\scshape\centering}}
\renewcommand{\subsection}{\@startsection{subsection}{2}{0pt}
  {12pt plus 3pt minus 2pt}{5pt plus 1pt}
  {\normalfont\bfseries\raggedright}}
\renewcommand{\paragraph}{\@startsection{paragraph}{4}{0pt}
  {7pt plus 2pt minus 1pt}{-.5em}{\normalfont\itshape}}
\renewcommand{\@captionfont}{\normalfont\small}
\makeatother

\title[Sorting \(X+Y\) on the real RAM]{Sorting \(X+Y\) in sublogarithmic time\\
per output on the real RAM}
\author{\authorname}
\date{}

\begin{document}
\begin{abstract}
Fredman showed that \(O(n^2)\) comparisons suffice to sort the
\(n^2\) sums \(x_i+y_j\). We give a uniform deterministic algorithm
that sorts these sums in \(O(n^2\log n/\sqrt{\log\log n})\)
worst-case time on a real RAM with exact field operations and
comparisons. We reduce sorting to predecessor searches in short lists.
When we mispredict the rank of \(x_i+y_j\), we use the error to
guide later searches involving either \(x_i\) or \(y_j\), even in
other lists. We prove a packing bound for pairs of sums
across all distance scales and use it to show that correcting the
predictions costs \(O(n^2)\) time in total.
\end{abstract}
\maketitle
\vspace{-10pt}

\section{Introduction}\label{sec:intro}

The rows of the matrix \(A_{ij}=x_i+y_j\) are translates of one
another. If \(Y\) is sorted, a heap merges the rows in
\(O(n^2\log n)\) time. The same bound holds for \(n\) unrelated
sorted lists of length \(n\). How much time can one save by using
the fact that all the lists are translates?

Fredman~\cite{fredman} showed that \(O(n^2)\) comparisons of sums
suffice. A decision tree specifies which comparison to make at
each node. Finding that comparison efficiently is a separate problem.
Lambert~\cite{lambert} and Steiger and Streinu~\cite{steiger} achieved
the quadratic comparison bound in \(O(n^2\log n)\) time.
We give a uniform algorithm whose total running time is
\(o(n^2\log n)\).

\begin{theorem}\label{thm:main}
Let \(X=(x_0,\ldots,x_{n-1})\) and \(Y=(y_0,\ldots,y_{n-1})\) be strictly
increasing arrays of real numbers. On the real RAM of
Section~\ref{sec:model}, a deterministic uniform algorithm outputs all
\(n^2\) index pairs \((i,j)\) in increasing lexicographic order of
\((x_i+y_j,i,j)\) in worst-case time
\[
                  O\!\left(\frac{n^2\log(n+2)}
                           {\sqrt{\log\log(n+4)}}\right).
\]
The bound includes preprocessing and the two index writes per pair.
\end{theorem}

Here and below, time per output means total time divided by \(n^2\).
The theorem gives no delay bound between successive outputs.
The \(2n^2\) writes alone take quadratic time. Whether one can match
this bound remains open.

\subsection{Why searches can share work}\label{sec:overview}

Suppose we predict where a sum \(x_i+y_j\) belongs in a sorted list
of other sums. If the prediction fails, we can recover the rank by
binary search. To make such recoveries rare we need the failure to
inform subsequent predictions, even in different lists and even if
we never search for \(x_i+y_j\) again.

For the moment, take the keys to be integer sums \(z_{ij}=a_i+b_j\).
Consider a binary trie of the keys in one list. A branch of height
\(h\) separates the two halves of a dyadic interval of length
\(2^{h+1}\). We give each branch a preferred half. After the first
error at a branch we switch its preference. The next error there
must come from the opposite half. Pairing successive errors in this
way turns two failures into a gap between two query sums.

When \((i,j)\) fails at height \(h\), we increment a counter at
that height in row \(i\) and another in column \(j\). Once a counter
reaches a threshold, the corresponding row or column remembers the
height. Every list consults these same records. A future query using
that row or column can no longer fail at \(h\).

To use this bound we must relate the height of a branch to the size
of a gap. The integers \(2^h-1\) and \(2^h\) split at height \(h\)
despite having gap one. We translate all keys by a common integer
so that a gap in \([2^g,2^{g+1})\) can arise at only \(O(\log n)\)
heights (Lemma~\ref{lem:fork}).

How can we sum over \(g\) without paying for the number of scales?
Here we use the additive structure. Consider tuples of \(p\)
row indices and \(p\) column indices, with value
\[
             \sum_{r=1}^p a_{i_r}+\sum_{s=1}^p b_{j_s}.
\]
Changing one row index and one column index reproduces a gap
\(z_{ij}-z_{i'j'}\) in \(p^2\) choices of positions. At one end of
each such change, the number of nearby tuples at least doubles as
the radius grows by a factor of eight. A tuple belongs to a universe
of size \(n^{2p}\), so it can account for only \(O(p\log n)\)
such doublings across all scales. The gain is a factor of \(p\).
The row and column counters let us control how often different
choices of positions give the same witness.
Lemma~\ref{lem:search-packing} makes this argument precise.

\paragraph{Where the time saving comes from}
Write \(\ell\sim\log\log n\). We compute ranks in base \(B\)
with \(\log B=\Theta(\log n/\ell)\). Each of the \(O(\ell)\)
digits is the rank of the query in a table of fewer than \(B\)
splitters. Binary search in these tables would still cost
\(O(\log n)\) per rank. Instead the remembered heights restrict the
prediction to an interval of leaves. To find its first leaf
in preference order, we decompose the interval into windows at scales
\(1,w,w^2,\ldots\), where \(w\sim\log n\). The cost per digit,
including prefix tests, is \(O(\log B/\ell)\). Thus a rank costs \(O(\log n/\ell)\)
apart from corrections, which cost \(O(n^2)\) over the whole sort.

For a parameter \(t\), we keep keys in buffers of size
\(n^{O(1/t)}\). Locating a key's buffer takes \(O(t)\) rank queries. Sorting the buffers and finding
the insertion positions thus cost, respectively,
\[
            O\!\left(\frac{n^2\log n}{t}\right)
       \qquad\text{and}\qquad
            O\!\left(\frac{n^2t\log n}{\ell}\right).
\]
Balancing the terms gives \(t=\Theta(\sqrt{\ell})\).

\paragraph{From real inputs to integer sums}
Replacing keys by their ranks would in general destroy the additive
identity used in the tuple argument. We need a common pair of integer
axes. We obtain one by dividing the output into streams of blocks
whose relative order within each stream is already known. After
setting aside a small number of labels, we preserve all comparisons
within blocks using \(O(n)\) bits per coordinate. We restore the
omitted labels and merge the streams using the original sums.

It takes only quadratic time to recover every digit of the \(2n\)
coordinates. Doing the same for all \(n^2\) sums could take cubic
time. We show how to test long prefixes of a sum directly from data
stored at its two coordinates.

Section~\ref{sec:controller} gives the reduction to rank queries.
The search and packing arguments in Section~\ref{sec:search} can be
read independently of the construction of the integer axes and
prefix dictionaries in Sections~\ref{sec:encoding}--\ref{sec:service}.

\subsection{Comparison bounds and related work}

A comparison of two sums is also a comparison of two differences,
\[
 x_i+y_j < x_{i'}+y_{j'}
 \quad\Longleftrightarrow\quad
 x_i-x_{i'} < y_{j'}-y_j .
\]
Let \(m=O(n^4)\) be the number of equality hyperplanes in dimension \(2n\).
The hyperplane arrangement bound gives at most
\(\sum_{k=0}^{2n}\binom{m}{k}=n^{O(n)}\) strict orders.
An infinitesimal perturbation by row index and then column index
realizes our tie rule. Thus the logarithm of the number of possible
orders is only \(O(n\log n)\). With a richer class of queries, Kane,
Lovett and Moran~\cite[Theorem~1.2 of the preprint]{klm} obtained
decision trees of depth \(O(n\log^2 n)\) for sorting a sumset.
Their queries can involve up to eight input coordinates.

The Open Problems Project lists the running-time question as Problem~41~\cite{topp}. A proposed quadratic-time algorithm of
Mundhra~\cite[Algorithm~2.1]{mundhra} can spend cubic time scanning
its list.\footnote{For \(x_i=i\) and \(y_j=nj\), the first insertion
in row \(i\) has position \(i\). Only that insertion saves a pointer
for the next row. The scan pointer therefore starts at
\(\max(0,i-1)\) and ends at \((i+1)n-1\), since the last insertion
is a new maximum. Each successful test advances the pointer by one.
Summing the advances over the rows gives \((n^3+n-2)/2\).
The example with spacing \(n+1\) appears in~\cite{scan}.}
Bremner et al.~\cite{necklaces} study order statistics along
antidiagonals of the sum matrix. Corollary~\ref{cor:arbitrary}
gives the full sorted lists on all antidiagonals, even for unordered
inputs with repetitions.

\subsection{Model and conventions}\label{sec:model}

All logarithms are to base two. Put
\[
 N=n^2,\qquad \lambda(a)=1+\lfloor\log(a+1)\rfloor,\qquad
 w=\lambda(n),\qquad \ell=\lambda(w).
\]
An exact numerical register supports copying, comparison and the four
field operations at unit cost, with a nonzero divisor for division.
Numerical constants can be generated from zero and one. A word holds
\(Cw\) bits for a fixed, sufficiently large constant \(C\). Word operations
on bounded integers include addition, subtraction, multiplication,
integer quotient and remainder, comparisons and indirect addressing.
The algorithm charges reads, writes, control flow and construction of
all auxiliary tables. It uses polynomially many addresses. The two
register types are separate. A numerical register cannot be used as
an address, and its representation is inaccessible. There is no
floor or bit operation on it.

One useful consequence is that, given a nonnegative integer below
\(2^d\) in a numerical register, we can recover its digits in
\(O(d+1)\) operations. Generate the powers of two by doubling, then
compare and subtract in decreasing order. We use this procedure on
the integer coordinates constructed in Section~\ref{sec:encscale}.

We use mergesort, binary search and deterministic linear-time
selection~\cite{bfprt}. Union by size gives logarithmic time per
disjoint-set operation, since each increase in depth at least doubles
the component size. To merge sorted lists, maintain a binary tournament
on their front elements and update one root path per output. We
charge for initializing all buckets in a counting sort.

A sparse direct table starts with arbitrary contents. Store the
addresses already written in a dense array and their positions in a
reverse array. Accept a reverse index only if it lies in the current
dense array and points back to the requested address. Append an
address on its first write. This implements an initially empty map
in constant time per access. Disjoint ranges separate the arrays.
A fixed tuple of polynomially bounded indices fits in one address.

\section{From rank queries to sorting}\label{sec:controller}

The reduction has two competing objectives. We want each label to
participate in few searches, and we want very few labels to enter the
lists that we search. This second requirement lets us spend much more
than linear time preprocessing a list. We achieve both objectives by
indexing only the boundaries between buffers. A boundary is created
only when a buffer splits.

The input consists of disjoint nonempty lists, called \emph{groups},
of total length at most \(N\). We sort each group separately. Keys in
a group are strictly ordered and carry their original labels. Copying
and comparing them takes constant time.

A \emph{publication} makes a sorted array available for subsequent
queries. Its entries never change. We organize the array into short
tables. A \emph{visit} to one of these tables returns the inclusive
rank of a key, namely the number of entries at most that key. The
query and the entries of its table belong to the same group. Search
information can be shared across tables.

We shall bound three quantities. The number of visits controls the
search cost. The total length of the published arrays controls the
cost of indexing their entries. Finally, each new batch of arrays
incurs a common setup cost, even for a batch of very short arrays.
We must therefore limit the number of successive batches.

\paragraph{Parameters}
Assume \(n>0\) and \(\ell\ge1152\). For other sizes
merge-sort the labels by the required order. The threshold is a
convenient sufficient condition, far beyond practical input sizes.
Define
\begin{align*}
 t&=2^{\lfloor(\lambda(\ell)-2)/2\rfloor},
 & B&=2^{\lceil w/\ell\rceil},
 & Q&=2^{\lceil w/16\rceil},\\
 R&=2^{\lceil w/t\rceil},
 & H&=2tRB^{36},
 & d&=2\ell .
\end{align*}
In particular \(t^2\le\ell<8t^2\).
Each of \(B^d,R^{2t},Q^{32}\) exceeds \(N\). These three powers
and \(H\) have \(O(w)\) bits.
We have \(\ell^4\le 2^{\ell-2}\le w\) by elementary induction for
\(\ell\ge32\). It follows that
\begin{equation}\label{eq:separate}
 B\ge w^{20},\qquad B^{36}\le Q,\qquad
 \log H=O(w/t).
\end{equation}
Indeed \(w/\ell\ge\ell^3\ge20\log w\) and
\(36\lceil w/\ell\rceil\le72w/\ell\le w/16\).
Computing all parameters uses ordinary word arithmetic and \(O(w)\)
doublings. For later estimates, \(2^{w-2}\le n\) and
\(400\log w+2\le400\ell+2\le w\), so \(w^{400}\le n\)
throughout this branch.

\begin{proposition}[Workload of the outer algorithm]\label{prop:controller}
The groups can be sorted by an online sequence of visits to tables of
length \(<B\), with publications in \(s\) successive batches.
Let \(W\) count all entries of the published arrays, including repeated
copies, and let \(V\) count table visits. Then
\begin{align}
 s&\le 91Q^2,& W B^8&\le N,& W w^{20}&\le N,\label{eq:buildcounts}\\
 V&\le N\rho,& \rho&=124t\ell+60\ell\le w^4 .\label{eq:visits}
\end{align}
Every label is queried at most \(\rho\) times. The total length of
nonempty short tables is at most \(W\). Apart from preparing the
short-table search structures and serving the visits, the algorithm
takes \(O(Nw/t)\) time, including the sorting and naming of every
published array.
\end{proposition}

\subsection{A directory for rank queries}

\begin{figure}[htbp]
\centering
\begin{tikzpicture}[x=.72cm,y=.76cm,font=\small]
\node[anchor=east,text=quiet] at (-.35,2.15) {array index};
\foreach \i in {1,...,15}{
  \node[text=quiet] at (\i-.5,2.15) {\scriptsize \i};
}
\foreach \i in {0,...,14}{
  \draw[draw=quiet!55] (\i,1) rectangle ++(1,.72);
}
\foreach \i in {4,8,12}{
  \filldraw[fill=accent!15,draw=accent] (\i-1,1) rectangle ++(1,.72);
}
\foreach \i/\k in {1/3,2/5,3/6,4/8,5/11,6/14,7/15,8/19,9/21,10/25,11/28,12/31,13/34,14/40,15/48}{
  \node at (\i-.5,1.36) {\k};
}
\node[anchor=east,text=ink] at (-.35,1.36) {\(S\)};
\node[anchor=east,text=ink] at (-.35,.25) {\(h=1\)};
\foreach \i/\k in {4/8,8/19,12/31}{
  \draw[accent] (\i-.5,1)--(\i-.5,.54);
  \node[text=accent] at (\i-.5,.25) {\(\mathbf{\k}\)};
}
\draw[thick,detail] (8,.96)--(8,.8)--(11,.8)--(11,.96);
\node[anchor=east,text=ink] at (-.35,-.72) {\(h=0\)};
\foreach \i/\k in {1/3,2/5,3/6,5/11,6/14,7/15,13/34,14/40,15/48}{
  \node[text=quiet] at (\i-.5,-.72) {\k};
}
\draw[detail,fill=detail!6] (8,-1.11) rectangle (11,-.33);
\foreach \i/\k in {9/21,10/25,11/28}{
  \node[text=detail] at (\i-.5,-.72) {\(\mathbf{\k}\)};
}
\draw[detail,->] (9.5,.79)--(9.5,-.28);
\end{tikzpicture}
\caption{A rank query with \(B=4\) and two digits. For the key 25,
the first table \((8,19,31)\) returns 2. The next table
\((21,25,28)\) also returns 2. The inclusive rank is \(2\cdot4+2=10\).
Each entry belongs to exactly one table.}
\label{fig:directory}
\end{figure}
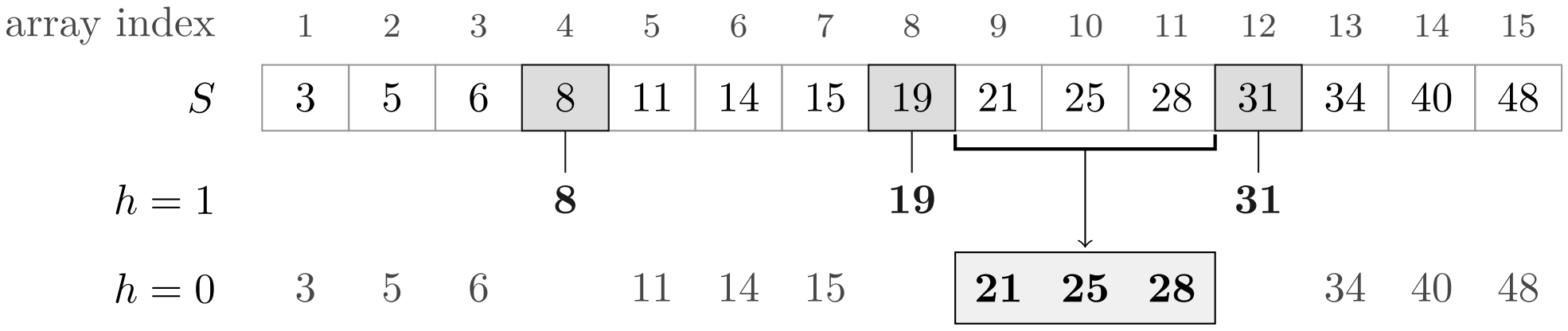

Consider an increasing array \(S[1..m]\) with \(m\le N\). Express its
inclusive rank \(u\) in \(d\) base-\(B\) digits, including leading
zeroes. Suppose the digits above position \(h\) have given
\(j=\lfloor u/B^{h+1}\rfloor\), initially zero. Probe the table
\begin{equation}\label{eq:dir}
 \big(S[(jB+a)B^h]:1\le a<B,\ (jB+a)B^h\le m\big)
\end{equation}
in increasing \(a\) (Figure~\ref{fig:directory}). Precisely the entries whose indices are at most
\(u\) qualify. Thus the returned rank is digit \(h\), and replacing
\(j\) by \(jB+\text{digit}\) maintains the invariant. At the end it is
\(u\). The empty table always gives zero.

Index the tables by \((h,j)\) with
\(0\le j\le\lfloor m/B^{h+1}\rfloor\).
Each index \(1\le i\le m\) occurs just once, at the largest \(h\)
with \(B^h\mid i\). At this height, \(i/B^h=jB+a\) with
\(1\le a<B\) determines its table. This is why using \(d\) digits
does not multiply the number of stored splitters by \(d\).
The directory can be constructed by visiting the indicated pairs
\((h,j)\) and writing exactly the existing entries. The number of
headers is at most \(d+\sum_{h\ge0}m/B^{h+1}\le d+m\).
A null handle suffices for an empty array or table.

\Needspace{9\baselineskip}
\subsection{Sorting one block by insertion}

A block has at most \(Q^2\) labels. Insert them in reverse list order.
Maintain unsorted buffers partitioned by increasing lower boundaries.
The first boundary is a sentinel below every key. Each other boundary
is the minimum of its own buffer at creation and remains in it.
A buffer contains keys from its inclusive lower boundary up to, but
excluding, the next boundary. Each real boundary is represented by
its label. The sentinel has a separate flag.

Store the real boundaries in \(2t\) disjoint sorted arrays, initially
empty. To insert \(x\), query each array for the inclusive rank of
\(x\), read the last qualifying boundary in each nonempty prefix,
and take their maximum, including the sentinel as a candidate.
The resulting handle identifies precisely the buffer containing
the insertion position of \(x\). Append \(x\). On reaching \(2H+1\)
entries, sort the buffer by comparisons, split it into its first \(H\)
and last \(H+1\) entries, and install the first key of the latter as
a new boundary. This maintains the invariant. For the final traversal,
sort the boundaries by comparisons, sort each remaining buffer and
concatenate the buffers in boundary order.

\paragraph{Publishing new boundaries}
Number the levels \(1,\ldots,2t\). Start a carry consisting of the new
boundary. At level \(i\), combine it with the resident array. If the
combined length is strictly below \(R^i\), sort and publish the
combined array there and stop. Otherwise clear the level and carry
the combined list to level \(i+1\). The last level can always accept
the carry since \(R^{2t}>N\). Accumulate references during the carry
and copy the entries only once, at its destination.

\begin{lemma}\label{lem:copies}
On a block of length \(m\), at most \(m/B^{36}\) boundary entries
are published, with repeated publications counted. The local work
apart from publications and rank queries is \(O(mw/t)\) for \(m>0\).
\end{lemma}
\begin{proof}
There are \(a\le m/H\) splits, because each creates a new buffer
of size at least \(H\), and no later split produces a smaller one.
For level \(i\), each arriving carry has at least \(R^{i-1}\) entries.
Each of the \(a\) boundaries enters that level at most once in a
carry, since it never descends. There are at most \(a/R^{i-1}\)
arrivals and each publication has fewer than \(R^i\) entries.
Summing gives \(2tRa\le m/B^{36}\).

The volume sorted at splits is at most \(a(2H+1)\le3m\).
The final buffers contain \(m\) entries in total, with none longer
than \(2H\). Their sorting and all splits cost \(O(m\log(2H+1))\).
Sorting the final boundaries costs \(O(aw)\). Initializing the levels,
checking their answers and moving array handles cost \(O(mt)\).
Both \(t\) and \(\log(2H+1)\) are \(O(w/t)\) by~\eqref{eq:separate}
and \(t^2\le\ell\le w\). Buffer handles can be indexed by boundary
labels and the block identifier.
\end{proof}

\Needspace{7\baselineskip}
\subsection{Reducing the number of successive batches}

Inserting one key at a time into a single large group could force
a long sequence of rebuilds. We break this dependence by sorting
small pieces simultaneously and sampling every \(Q\)-th element of
each sorted piece. The samples divide the group into smaller lists.
In this way the number of successive batches is governed by the
piece size even if the original group contains all \(N\) labels.

For \(j\ge2\) let the current list have length \(m\le Q^j\).
If \(j=2\), use the block algorithm above. Otherwise, do the following.
\begin{enumerate}
\item Split the list into consecutive pieces of at most \(Q^2\)
labels, all but possibly the last of length \(Q^2\).
Sort the pieces independently by the block algorithm.
\item Mark the entries in positions \(Q,2Q,\ldots\) of every sorted
piece. Sort the union of the marks by comparisons and publish this
array \(S\) if nonempty.
\item For each label in the concatenation of the pieces, find its
inclusive rank in \(S\). Distribute the labels stably by rank into
\(|S|+1\) lists, including the marked labels in the distribution.
Recursively sort these lists with exponent \(j-1\) and concatenate
the results in rank order.
\end{enumerate}
Two entries separated by at least \(Q\) positions in the same
piece have different ranks. There is a mark strictly after the earlier
position and at or before the later position. Each rank therefore
receives at most \(Q\) entries from each of at most \(Q^{j-2}\) pieces.
This proves the size invariant for the recursion. A smaller rank
implies a smaller key, so induction gives the correct order, with no
duplication or loss. Sorting the marks by ordinary comparison sorting
is intentional. They contribute to the publication bound, and they
do not cause an additional recursive sort.

\paragraph{Scheduling}
Start at \(j=32\). Simulate independent lists in order, one step at a
time, with a barrier after each step. One step of a block handles one
insertion. It issues the \(2t\) array queries, uses their answers and
proposes at most one new array. The routing stage after the block sorts
has two steps, the first for publication and the second for all reads
from that publication. Empty tables can be represented by the null
handle throughout. In a step, answer all pending requests from left to
right, including the updates of the search state, before building the
proposed arrays in one batch. The answers are used in the requesting
block only. A rank query may depend on earlier digits of the same
rank. These digit reads are sequential and use no intervening
publication. All scheduled reads thus concern earlier publications.

A list of active tasks suffices. Each task has its input slice, result
slot and a pointer to a parent holding the number of unfinished
children. A parent replaces itself by its ordered children when they
become ready and resumes on the last completion. The children occupy
a consecutive part of the ordered task list. Splicing new tasks and
collecting child results costs linear time in their number. Completed
children cost nothing while waiting. Empty lists can follow the same
two-step routing convention with a single empty descendant. Over any
recursion depth there are at most the previous number of lists plus
\(N/Q\) new lists, since each additional list requires one mark.
Initially there are at most \(N\) nonempty groups. Consequently the
empty-list overhead and bucket initialization take \(O(N)\) time over
the fixed number of depths. Nonempty blocks have at most \(Q^2\)
steps, and the total number of block steps counted with multiplicity
is at most \(31N\).

\paragraph{Naming an array}
Use a binary trie on sequences of fixed-width row and column labels
in sorted order. A terminal record stores the first publication serial
for that exact sequence. Each copied label costs \(O(w)\) time to
insert. A match in the trie is unambiguous even if a sequence is a prefix
of another, since it must end at a terminal record.
Store with each nonempty table the serial of the array and its local
index \((m+1)h+j\) from~\eqref{eq:dir}. Distinct names have disjoint
storage. Repeated publications of the same array can reuse the
existing records, including their branch preferences and counters.
The order of first publication is fixed even within a batch. There
are at most \(W\) nonempty publications, and \(h<2\ell,\ j\le N\).
These addresses have \(O(w)\) bits.
For a repeated publication, the mutable records keep the serial of
the first publication. An immutable prefix dictionary, if rebuilt,
gets the serial of the current publication and its own batch pointer.
The membership of a label in at most one group prevents reuse of a
nonempty array between incompatible groups.

\begin{proof}[Proof of Proposition~\ref{prop:controller}]
A chain of successive batches has length at most
\(31Q^2+60\le91Q^2\). Every label participates in 31 block sorts and
30 routing distributions. Its total number of visits, including
visits to empty tables, is at most
\[
 (31\cdot2t+30)2\ell=124t\ell+60\ell\le w^4 .
\]
The inequality follows from \(t\le\ell\), \(\ell^4\le w\) and the
large-branch threshold. Lemma~\ref{lem:copies} and the count of marks
give
\[
 W\le \frac{31N}{B^{36}}+\frac{30N}{Q}
    \le \frac{61N}{B^{36}}.
\]
Both inequalities for \(W\) in~\eqref{eq:buildcounts} follow
from~\eqref{eq:separate}. Every published entry occurs in just one
short table in its directory. The total time to sort, copy and name
the arrays and construct their directory headers is \(O(Ww)=O(N)\).
The extra bookkeeping for each digit is constant and can be charged
to its visit. Even counting it separately costs
\(O(Nt\ell)=O(Nw/t)\). Combining this with the local work and
scheduling bounds proves the proposition.
\end{proof}

\section{Encoding the comparisons}\label{sec:encoding}

It would be enough to replace \(X\) and \(Y\) by integer arrays
preserving every comparison between two sums. There are
\(\Theta(n^4)\) such comparisons. We can dispense with most of them
by deciding in advance which comparisons the sort may ask.

The first step partitions the labels into a polylogarithmic number
of streams. Within each stream the order between blocks is already
known. The remaining comparisons have a useful sparsity property.
After fixing three of the four indices in a comparison and their
roles, there is at most one possible fourth index.
We use this property to describe the relevant comparisons by a short
list of linear forms. Section~\ref{sec:encscale} realizes their signs
on integer coordinates. We will also need control of the relative
magnitudes of the forms, since Section~\ref{sec:service} uses these
magnitudes to distinguish prefixes of the integer sums.

Use \(M=2n\) sites \(X_i,Y_j\) with \(0\le i,j<n\), \(N=n^2\) labels
\((i,j)\), and the parameters
\[
 k=w^{40},\qquad r=2^{3\lfloor w/8\rfloor},\qquad T=289r^2 .
\]
Throughout this section \(n\) is sufficiently large.
A site's color specifies the axis and the index modulo \(k\).
A comparison of a pair of labels is a linear form on the sites,
evaluated by subtracting one sum from the other.  A \emph{signed
difference} is the difference of two signed coordinates, with zero
also allowed as an endpoint.  Thus two terms of a comparison always
form a signed difference, regardless of their signs.

The first two paragraphs of the theorem describe what the sorting
algorithm receives. The rest gives the additional information used
to build the search dictionaries. In particular, the \emph{pins} are
coordinates we can afford to handle individually. Once we set them
to zero, each equation called a \emph{release} reduces to a signed
equality between two coordinates.

\begin{theorem}[Encoding and comparison certificates]\label{thm:front}
In \(O(N\ell)\) deterministic time we can partition the labels into
one sorted stream of size \(O(N/w)\) and at most \(w^{205}\) further
streams.  Each further stream is divided into blocks.  Every label in
an earlier block strictly precedes every label in a later block of the
same stream.  Both index residues are fixed within a block.  We mark
\(O(n^{7/4}w)\) labels in total in these blocks.

The algorithm produces strictly increasing integer axes \(v\) with
\(0\le v_u<2^{26n+3}\) at every site.  Use the tagged axes
\begin{equation}\label{eq:taggedaxes}
 z_{X_i}=2^{2w}v_{X_i}+2^wi+\sigma,\qquad
 z_{Y_j}=2^{2w}v_{Y_j}+j,
\end{equation}
where \(\sigma\) may be zero or a common shift chosen later.
All tagged sums are distinct.  Their order on the unmarked labels of
each block is the required order, including the prescribed tie rule.

The algorithm also gives a set \(S\) of \(D=O(n^{5/8}w^2)\) sites
called \emph{pins}, a list \(\mathcal R\) of \(O(nw)\) comparisons
called \emph{releases}, and a list \(\mathcal E\) of
\(O(N/w^{34})\) selected comparisons.  Each comparison \(f\) has a
positive magnitude \(\mu_f\) on the perturbed real input defined
below.  Let \(\delta_f=|f(z)|\).
\begin{enumerate}
\item Each release has two terms on pinned sites.  Each \(e\in\mathcal E\)
has two terms that sum to zero on every vector \(u\) satisfying
\[
 u|_S=0,\qquad f(u)=0
 \quad(f\in\mathcal R,\ \mu_f\le\mu_e).
\]
These two terms are specified.  The assertion holds for integer
vectors as well as over the input field.
\item Every comparison \(e\) between distinct unmarked labels of a block,
in a suitable orientation, has a representation
\begin{equation}\label{eq:encpath}
 e=e_1-e_2+e_3,\qquad e_i\in\mathcal E,\qquad
 \mu_{e_i}\le\mu_e .
\end{equation}
The representation is an identity of linear forms.  It need not be
listed for every pair.
\item For all comparisons in the two lists and all comparisons in
part~2,
\begin{equation}\label{eq:encgap}
 \delta_e>0,\qquad \mu_f\le\mu_e\ \Longrightarrow\ \delta_f<9\delta_e .
\end{equation}
\end{enumerate}
\end{theorem}

\subsection{Centers and ordered streams}\label{sec:encstreams}

A comparison can be sparse only relative to a separation scale.
We use the distance to a nearest site of the same color. The aim is
to put two sums in the same block only when their gap is small at
all four of their sites. If a fourth site could be replaced by another
of the same color, the resulting change in the sum would be too large
for both comparisons to qualify.

Divide both axes by one plus the sum of their spans.  This preserves
the desired order and makes each span less than one.  Let \(R_u\)
be the distance from site \(u\) to its nearest other site of the
same color, or one if none exists.  Only the neighbors \(k\) indices
away need inspection.  For a label \(a=(i,j)\) write
\(s_a=x_i+y_j\) on the normalized input and
\(\rho_a=\min(R_{X_i},R_{Y_j})\).
We group labels so that any two labels in a common block satisfy
\begin{equation}\label{eq:encclose}
 32|s_a-s_b|\le 3\min(\rho_a,\rho_b).
\end{equation}

Mark every \(k\)-th index on each axis, starting at zero.  These
temporary index marks are independent of the labels marked in
Theorem~\ref{thm:front}.  Use as candidate centers all labels with
at least one marked index, allowing multiplicities.  There are at
most \(2n\lceil n/k\rceil\le4N/k\) candidates.  For each label,
move the coordinate attaining \(\rho_a\) to its nearest mark in
value.  This produces a candidate \(c\) with
\(|s_a-s_c|\le\rho_a\), since an interval between same-color
neighbors contains a mark.  When there is no neighbor the span bound
suffices.  Two sweeps on each axis find all nearest marks.

Sort the candidates by value and build a balanced binary search tree
by taking successive middle ranks.  On the path from the root to
\(c\), assign \(a\) to the first center \(b\) with
\(|s_c-s_b|\le\rho_a\).  Such a center exists, and the distance
\(d_a=|s_a-s_b|\) is at most \(2\rho_a\).  For fixed depth,
different assigned centers in increasing rank give strictly increasing
original sums.  Indeed, at the first split separating those centers,
both candidate paths rejected the splitting value.  The two candidate
values lie on opposite sides of that value by more than the respective
radii.  Moving back to the original sums leaves them strictly on
opposite sides.  This reasoning works even with tied candidate values.
For each candidate store its path and the prefix minima of the
distances from that candidate.  The preparation costs \(O((N/k)w^2+N)\)
even if each path is built separately.  An array indexed by labels
maps a candidate to its rank, using its first occurrence in case of
duplicates.  Binary search on a path of length \(O(w)\) assigns a
label in \(O(\ell)\) time.

\paragraph{Sampling distances}
We need coarse scales for the positive distances without sorting all
\(N\) distances.  Put \(h=8\ell\) and \(q=w^8\), so \(2^h\ge q\).
Form the lists incident to each row, each column and each assigned
center label, using direct indexing.  Recursively partition each list
at its median distance, recursing only on the two strict sides,
for at most \(h\) levels.  A query for \(d>0\) succeeds at the first
median \(a\) satisfying
\[
 d\le16a,\qquad a\le16d.
\]
Otherwise follow the strict side of \(d\).  Save a pointer to a
successful median with the querying label.  A label of positive
distance is exceptional if all three searches fail.  The construction
and all searches take \(O(N\ell)\) time by linear-time median
selection~\cite{bfprt}.  A final sublist of a list of length \(L\)
has size at most \(L/2^h\).

\begin{lemma}\label{lem:encexceptions}
At most \(16N/w\) labels are exceptional.
\end{lemma}

\begin{proof}
Call two positive distances comparable when their ratio lies in
\([1/4,4]\).  Among the unsuccessful queries on a given list, all
those comparable to a fixed distance finish in one sublist.  Indeed
any two such distances differ by a factor at most \(16\), so a median
separating them would make a query succeed.  Thus the exceptions
comparable to any fixed distance have degree at most \(n/q\) in
each row and column and total count at most \(N/q\).
Give an exception a tag consisting of its center and its position in
the final sublist for that center.  Positions may be reused across
different sublists.  There are at most \(N/q\) possible tags in total
and comparable exceptions with a common tag coincide.

We use finite counting on tuples.  Set \(p=w^2\).
A tuple consists of \(p\) row indices and \(p\) column indices,
with repetitions allowed.  The following two kinds of points on the
line are counted with their names, including multiplicity.
\begin{itemize}
\item A left point is the sum of the \(2p\) coordinates of a tuple.
\item For a choice of one row slot and one column slot, a right point
is the sum on the other \(2p-2\) slots plus the center value of a
specified tag.  Its name includes the two slot positions and the tag.
\end{itemize}
There are \(n^{2p}\) left points and at most
\(p^2 n^{2p-2}N/q\le n^{2p}\) right points.  Write \(L_*\) for
the total number of points.  In the tuple of a left point, the
\(p^2\) slot pairs specify labels.  For each exceptional occurrence
join that point to the corresponding right point, using the tag of
the exception.  The edge length is its distance \(d_a\).

Keep only occurrences for which no other slot pair in the same tuple
carries a comparable exception.  Fix the two slots and the exception
in them.  Among the \(n^{2p-2}\) fillings, at most a fraction
\((p^2+2p)/q\le1/2\) are lost.  To see this, a pair avoiding the two
fixed slots sees at most \(N/q\) forbidden labels among \(N\).
A pair sharing one slot sees at most \(n/q\) forbidden indices among
\(n\).  Sum these fractions over the other slot pairs.  For \(E_*\)
exceptions, at least \(E_*p^2n^{2p-2}/2\) edges remain.

At each named point, the lengths of distinct remaining incident edges
are pairwise incomparable.  This follows on the left from the
deletion rule.  On the right, comparable exceptions with the given
tag would be equal, and the missing slots would then be determined.
For a point of value \(a\), let \(b(a,d)\) be the number of named
points at distance strictly less than \(d/2\).  On an edge of length
\(d\), these two open balls are disjoint, and both lie inside either
ball of radius \(2d\).  Charge the endpoint with smaller count,
breaking ties arbitrarily.  At the charged endpoint
\(b(a,4d)\ge2b(a,d)\).  Successive charges there, in increasing
length, therefore double a positive count bounded by \(L_*\).
Each endpoint receives at most \(1+\lfloor\log L_*\rfloor\le4pw\)
charges.  Comparing with the lower count yields
\[
 \tfrac12 E_*p^2 n^{2p-2}\le 2n^{2p}\,4pw,\qquad
 E_*\le16Nw/p=16N/w .
\]
All tuples and tags in this proof are used solely for counting.
\end{proof}

\paragraph{Assembling the blocks}
Sort the exceptional labels directly in \(O(N)\) time.
There are at most \((2n+4N/k)2^h=O(N/w^{32})\) sampled medians,
since \(2^\ell=O(w)\).  Sort the positive medians in increasing
order.  Retain the first and then each value greater than twice
the last retained value.  Each positive median \(a\) can be annotated
once with its retained representative \(b\) satisfying \(b\le a\le2b\).
Thus, using the first successful search for a nonexceptional
positive distance \(d\), we obtain
\[
 b/16\le d\le32b .
\]
Partition \([0,32b]\) into \(2^{14}\) equal subintervals, assigning
boundaries consistently, by fourteen bisections. Number the \(s\)
representatives from \(0\) in decreasing order. For representative
\(i\), use \(s-i\) and the subinterval number as the distance key
and \(i\bmod 10\) as a further color. Give distance zero a separate
least key and color zero.
Distinct representatives in one color differ by a factor greater
than \(2^{10}\), so distinct keys in one color order the distances
strictly.  In an equal positive key the distances differ by at most
\(b/512\), and \(b\le16d\le32\rho_a\) for each label in that key.

The stream index records the assigned depth, both index residues,
the side of the center (including equality on the left), and this
further color.  These five fields fit in radix \(10k\), so for
large \(n\) the number of streams is at most \((10k)^5\le w^{205}\).
Within each stream order the labels first by center rank and then
by distance key, reversing the latter on the left.  Use stable
counting passes on the distance key, center rank and stream index,
in that order.  Each range is \(O(N)\), so the passes include
initialization within \(O(N)\) time.  Make maximal equal-key runs
with common center into blocks.  The separation by depth and the
ordering of the distances give the asserted strict order between
blocks.  The diameter estimate gives~\eqref{eq:encclose}, also
when both distances vanish.

\subsection{Sparse records and an implicit family of constraints}
\label{sec:encconstraints}

Use one record for each positive same-color difference on each axis.
For each upper index enumerate its predecessors in steps of \(k\).
The two lists together have length \(L=O(N/k)\), since a given index
has at most \(n/k\) predecessors of its color.  Initially sort both
lists together.  Let \(\gamma\) be the minimum of all radii and all
positive gaps between consecutive distinct record values.  Perturb
the normalized row coordinates, leaving the column coordinates fixed,
to give the site vector
\[
 \xi_{X_i}=x_i+i\gamma/(100n),\qquad \xi_{Y_j}=y_j .
\]
To obtain the offsets in the exact field, count \(n\) by adding one
at each index, form \(\gamma/(100n)\) and use repeated addition.
Update and sort the lists.  Every row difference grows by a positive
amount less than \(\gamma/100\).  Every strict order between a row
record and a column record is preserved, and a tie now favors the
label with smaller row index in increasing order.

For \(i>i'\) and \(j'>j\) write \(A(u)=u_{X_i}-u_{X_{i'}}\) and
\(B(u)=u_{Y_{j'}}-u_{Y_j}\) for the two record forms.  The
comparison \(e=A-B\) tests \((i,j)\) against \((i',j')\).  Define
\[
 \mu_e=|e(\xi)|,\qquad
 e\text{ is eligible if }\quad 8\mu_e\le
 \min_{a\in\operatorname{supp}(e)} R_a .
\]
All magnitudes are positive.  Every distinct pair within a block
has this form up to reversal.  Indeed, a nontrivial change of either
index alone has size at least the radii at its two endpoints.
Thus~\eqref{eq:encclose} forces both indices to change and in
opposite directions.  Eligibility follows from
\(3/32+1/100<1/8\).

Fix any three distinct sites and specify their roles among the four
positions of \(e\).  The color of the missing site is prescribed.
Two different completions \(a,b\) would change \(e(\xi)\) by at
least \(\max(R_a,R_b)\), since the perturbation only increases
same-axis distances.  Two eligible completions would change it by
at most \((R_a+R_b)/8\).  Consequently a prescribed triple of
sites occurs in at most \(24\) eligible comparisons, allowing all
placements.  This bound concerns the entire implicit product.

\subsection{Exposing signed equations}\label{sec:encrelease}

A comparison involves four terms, whereas a signed graph edge
relates only two. Our aim is to arrange that two terms already cancel
by the time a comparison is needed. We order the equations
by gap magnitude. A cancellation proved using smaller gaps remains
available at every larger scale.

We use homogeneous equations to track linear implications.  These
equations are imposed on auxiliary vectors \(u\).  Their right-hand
sides need not agree with the values of the tests on \(\xi\).
Start with no pins or releases.  At a threshold \(d\), impose
\(u|_S=0\) and the equations \(f(u)=0\) for releases with
\(\mu_f\le d\).  A release has two designated terms on pins, so
this is a system of signed equalities \(u_a=\pm u_b\) with some
coordinates fixed to zero.  A component is either forced to zero
or has one free coordinate, with all other coordinates obtained
by specified signs.  A sign conflict forces zero.  We say that two
terms of a test \emph{cancel at \(d\)} if their sum vanishes on the
solution space at \(d\).  This is a signed connectivity test, the
same over the integers and any ordered field.  In particular any
two terms on forced-zero components cancel.  Adding pins or releases
or increasing \(d\) preserves cancellation.

Give each site \(v\) a lower threshold \(b_v\), initially zero.
In one round, take at each \(v\) the first \(T\) eligible comparisons
incident to \(v\), or all if fewer, subject to
\begin{equation}\label{eq:encpass}
 \mu_e\ge b_a\text{ for all four sites }a,\qquad
 \text{the term at }v\text{ cancels with no other term at }\mu_e .
\end{equation}
Order by increasing magnitude and then by the two record identifiers.
Use the old state throughout the round.  Append every reported
comparison to a list of omissions.  Repetitions across lists or
rounds are allowed, and omissions are still available during later
rounds.  Set the new \(b_v\) to the last magnitude in a full list
and to \(+\infty\) for a short list.  The following lemma supplies
a release for each full list.

\begin{lemma}[Common pins]\label{lem:encpins}
In one round, \(O((M/r)w)\) additional pins suffice to select, in
each full list for \(v\), one comparison with two newly designated
pinned sites other than \(v\).  All lists together can be processed
deterministically in \(O((MT+M^2/r)w^3)\) time.
\end{lemma}

\begin{proof}
For each full list make a simple undirected graph \(G\) on the \(M\)
sites.  Each comparison contributes the triangle on its three sites
other than \(v\).  Hitting both ends of some edge suffices.
For any set \(H\) of sites, counting edges in both orientations gives
\begin{equation}\label{eq:encdense}
 |H|^2 + \#\{(a,b)\mid ab\in E(G),\ a,b\notin H\}
   \ \ge\ T/24\ >\ 12r^2 .
\end{equation}
Indeed each triangle has two sites either both in \(H\) or both
outside, and the triple bound with \(v\) gives multiplicity at most
\(24\) for a chosen ordered pair.

For a common tentative selection \(P\) in this round, let \(A_G\)
be the set of neighbors of \(P\) in \(G\).  The potential
\(\phi_G\) is zero if \(P\) contains an edge and otherwise equals
\(2r+1-\min(2r,|A_G|)\).  Let \(g_G(a)\) be its decrease on adding
\(a\).  We claim
\[
 \sum_a g_G(a)\ \ge\ r\phi_G .
\]
For a graph still needing a hit, every member of \(A_G\) has gain
\(\phi_G\), proving the claim if \(|A_G|\ge r\).  Otherwise suppose
the claim fails and put \(H=\{a:g_G(a)\ge r\}\).  The total gain
is at most \(3r^2\), hence \(|H|\le3r\).  Every neighbor of \(P\)
is in \(H\).  For \(a\notin H\), its gain counts at least all its
neighbors outside \(H\).  They are newly covered, and clipping at
\(2r\) cannot affect a gain below \(r\) when \(|A_G|<r\).
The left side of~\eqref{eq:encdense} is therefore at most
\(9r^2+3r^2\), a contradiction.

Round each gain down to a power of two, keeping zero fixed.  At each
step pick a site maximizing the sum of the rounded gains, with fixed
tie breaking.  By the claim and averaging, this reduces
\(\Phi=\sum_G\phi_G\) by at least \(r\Phi/(2M)\).
Starting from \(P=\varnothing\) we have \(\Phi\le M(2r+1)\).
After \(\lfloor 2M/r\rfloor+1\) choices the remaining potential is
at most half its starting value for that group of choices, by the
geometric decrease.  Hence
\[
 \bigl(1+\lfloor\log (M(2r+1))\rfloor\bigr)
 \bigl(1+\lfloor 2M/r\rfloor\bigr)
\]
choices suffice.  A site already pinned in an earlier round may
be designated again.

For the implementation, store distinct adjacency lists by graph
and site.  Initialize them by sorting and deduplication, using sparse
indices for incident sites.  In each graph store the size and
membership of \(A_G\), its hit flag and for each incident site \(a\)
the count \(c_a\) of its neighbors outside \(A_G\).  Until the graph
is hit its gain at \(a\) equals \(\phi_G\) for \(a\in A_G\), and
\(\min(\phi_G-1,c_a)\) otherwise.  Thus the rounded score can change
away from a local update only if the rounded value of \(\phi_G\)
or of \(\max(0,\phi_G-1)\) drops.  Rescan all incident sites on
such drops, at most \(O(w)\) times per graph.  Otherwise update
only newly covered sites and the neighbors whose counts change.
An adjacency list is scanned once on first selection of its site
and once on first coverage.  Keep a global array of score sums
and replace individual contributions as they change.  Each choice
scans \(M\) scores and visits at most \(M\) graphs, apart from
these updates.  Allowing \(O(w)\) per dictionary operation and
rounding by doubling, the \(O(MT)\) initial edge occurrences and
the stated number of choices give the claimed bound.  One last
scan of each full list finds a witnessing comparison and pair.
\end{proof}

Add the pins and release the selected comparisons at their
\emph{own} magnitudes.  With the two designated terms set to zero,
a release joins its target \(v\) by a signed relation to the fourth
site \(u\).

\begin{lemma}\label{lem:encgrowth}
After \(J=1+\lfloor\log M\rfloor\) rounds, every eligible comparison
outside the omissions has a canceling pair at its magnitude.  There
are at most \(JMT\) omissions, \(JM\) releases, and
\(D=O(n^{5/8}w^2)\) distinct pins.
\end{lemma}

\begin{proof}
After \(s\) rounds, for every finite \(d\ge b_v\), the site \(v\)
is forced to zero at \(d\) or belongs to a free component of at
least \(2^s\) sites.  This holds initially.  For the induction step,
a finite new threshold implies a full list.  Let \(d'\) be the
magnitude of its selected release and \(u\) the other endpoint of
the new signed relation.  Condition~\eqref{eq:encpass} makes \(d'\)
at least both old thresholds.  Apply induction to the old graph
at \(d'\).  If one endpoint is forced to zero then both become
so.  If they are in the same free component, the relation must
conflict with its signs, since cancellation failed at \(d'\).
Otherwise two disjoint free components of size at least \(2^s\)
are joined.  Further constraints can only join components or force
zero, and \(d'\) is at most the new threshold.

Suppose a comparison outside the omissions still has no canceling
pair at its magnitude.  It never had one there.  It passes all four
thresholds initially, and whenever this holds, its absence from all
four reports implies that all four lists are full with last magnitude
at most its own.  Thus it keeps passing, even at ties.  After \(J\)
rounds, \(2^J>M\) forces all four sites to zero, a contradiction.
The counts follow by summing the per-round bounds and using
\(r=\Theta(n^{3/8})\).
\end{proof}

\subsection{Reporting the lists without enumerating their product}
\label{sec:encreport}

The time bound depends on filtering comparisons that have already
been resolved \emph{before} enumerating the \(T\) smallest.
Here is the construction of one round.  All identifiers, ranks,
counts and tree indices below are polynomially bounded.

\paragraph{Thresholds for signed connectivity}
Represent a site by two signed copies and use a shared class for
zero.  Process the pins, then releases in order of magnitude.  Each
signed equality identifies the corresponding two copies and also
their negatives.  If a class is joined to its own negative, identify
both with zero.  This maintains exactly the equality classes of the
signed coordinates on the homogeneous solution space.  To give these
classes an interval order, maintain a linked sequence per class.
Concatenate the sequences at each union and label the new boundary
by the threshold of the union.  Initial pin unions have threshold
zero.  Join remaining sequences at the end with infinite boundary
labels.  One may suppress the zero vertex, taking the maximum of
the adjacent boundaries on deletion.  This gives an order of the
\(2M\) signed copies in which two ranks are connected at \(d\) if
and only if every intervening boundary is at most \(d\).  Indeed,
the classes at every stage remain contiguous through all subsequent
concatenations.  Tied thresholds take effect together.  Use union
by size and store sequence endpoints at the roots.  A binary interval
tree of boundary maxima gives the threshold for a pair in \(O(w)\)
time.  Equivalently, store maxima to the separating midpoint at
each tree level by sweeps.  Building the order and these arrays
takes \(O((M+|\mathcal R|)w)\) time with the current releases.

\paragraph{Reducing the tests to local intervals}
Fix one of the four roles of the target site.  Call the record
containing it the source and the other record the destination.
Treat the two possible signs of the difference between record
values separately.  The four lower thresholds and four radius
bounds are local interval conditions on the magnitude \(d\),
two sites on each record.  The noncancellation test against the
other endpoint of the source is also local.

For each destination site, noncancellation means that the signed
target and the appropriately signed destination are disconnected
at \(d\).  To separate this test, use a balanced binary tree on
the signed ranks.  A pair of different ranks has a unique split
where they lie on opposite sides.  Record the node and the
orientation of the split.  Each rank participates in \(O(w)\)
choices, one per ancestor.  Write \(c\) for the first rank of the
right child, between the two ranks inclusively.  By the interval
property the two ranks are connected exactly when both are
connected to \(c\).  The disjoint possibilities for disconnection
are
\[
 \text{source disconnected from }c,\qquad
 \text{or}\qquad
 \begin{array}{l}
 \text{source connected to }c,\\[-2pt]
 \text{destination disconnected from }c .
 \end{array}
\]
For a fixed split, orientation and case, these are local upper or
lower tests on \(d\) at the two records.  Copy the records over
the choices for both destination sites and both cases.  Each record
has \(O(w^2)\) copies.  Every passing pair has a unique common
choice and every failing pair is rejected.  The tests now consist
only of intervals, with strictness flags at their endpoints.

\paragraph{Factoring the numerical windows}
Rank the two record lists by value, resolving ties by identifier.
For a fixed source and sign, \(d\) is monotone in the destination
rank, so the source interval gives a destination rank interval
by binary search.  Conversely the destination tests give a source
rank interval.  Decompose each rank interval into disjoint maximal
dyadic subintervals using the same balanced tree, with padding if
needed.  An interval has \(O(w)\) such pieces, and an individual
rank belongs to \(O(w)\) tree nodes, counting one per depth.  Use a
key consisting of the previous choices and two tree nodes.  The
source supplies its allowed
destination pieces and the ancestors of its own rank, including
its leaf.  The destination supplies the ancestors of its own
rank and its allowed source pieces.  The two records share exactly
one key if they pass, since a contained point belongs to a unique
piece on each side.

Sort records by these keys.  Within one key, order destinations
in the direction of increasing distance from any matching source,
breaking equal values by increasing identifier.  This direction
is fixed by the sign.  Give each source occurrence its own cursor
into the shared destination list.  Merge the lists at each target
using a tournament, combining its possible roles, and stop at
\(T\) outputs or exhaustion.  No comparison is duplicated at a
fixed target.  The tie order is the specified order of record pairs
because the source is fixed in each list.

For a conservative bound allow \(O(w^2)\) nodes for each point
or interval and \(O(w)\) time per key occurrence, including sorting
and pointer construction.  There are \(O(Lw^6)\) occurrences.
The rank searches and connectivity queries fit within the same
bound.  The tournaments have polynomial size and report at most
\(MT\) entries, with \(O(w)\) work per extraction.  The total
over \(O(w)\) rounds, including Lemma~\ref{lem:encpins}, is
\[
 O\bigl(Lw^8+(MT+M^2/r)w^4+Mw^3\bigr)=O(N).
\]
The two record lists are built once and reused.  Each new round
initializes only the arrays for its actual records, sites and
lists.

\subsection{Three comparisons suffice per implicit constraint}
\label{sec:encstars}

After the final round, delete the omitted pairs from the eligible
product.  Factor the remaining product using the two numerical
windows above with only the radius constraints, treating both signs
separately.  For each row record, sort the identifiers of its
omitted column partners, remove duplicates and decompose the
complement into intervals.  Include a third dyadic node in the
key, using these allowed intervals on the row side and the path
to the identifier on the column side.  This removes exactly the
omitted pairs.  The total number of complementary intervals is
\(O(L+JMT)\).  Even allowing \(O(w^2)\) nodes per coordinate,
the sum of the side lengths of the resulting complete bipartite
products is
\[
 O((L+JMT)w^6)=O(N/w^{34}),
\]
and generating and sorting their keys takes \(O(N)\) time.

In each nonempty product reflect both numerical record values
if necessary so that the column value \(b\) exceeds the row value
\(a\) throughout the product.  Choose a row with largest \(a_*\)
and a column with smallest \(b_*\).  Select all pairs incident to
one of these two records.  For any pair \((a,b)\) the three
selected pairs
\[
 (a,b_*),\qquad (a_*,b_*),\qquad (a_*,b)
\]
have magnitudes at most \(b-a\) and their original comparison
forms give~\eqref{eq:encpath}.  The identity allows repeated
pairs.  Concatenating these selections gives \(\mathcal E\).
Find a canceling pair for each selected comparison by testing the
six possibilities in the final signed order.  Existence follows
from Lemma~\ref{lem:encgrowth}.  For each omitted pair mark the
two labels it compares, using one Boolean array on all labels.
At most \(2JMT=O(n^{7/4}w)\) labels are marked.  Every comparison
needed within an unmarked block has survived the deletion.

\section{Integer coordinates of linear bit length}
\label{sec:encscale}

The remaining task in Theorem~\ref{thm:front} is to replace the real
coordinates by integers of \(O(n)\) bits. Scaling all coordinates
by the reciprocal of the smallest gap would make the bit length
depend on the input. Instead we take the comparisons in order of
increasing magnitude. At each independent comparison we choose a
direction in which to adjust its value while leaving all earlier
values fixed. The main estimate bounds the cumulative growth of these
adjustments.

The input consists of the perturbed vector \(\xi\), the pins,
the releases and the selected comparisons. Call every eligible comparison outside the omissions
\emph{protected}, and include all releases among the protected
comparisons, even when omitted.  Order the list consisting of
\(\mathcal R,\mathcal E\) and all consecutive axis differences by
increasing magnitude on \(\xi\), putting releases first at ties.
Orient each form \(f\) so that \(f(\xi)=\mu_f>0\).  A changed
orientation of a comparison negates both its pairs of terms.  The
identity~\eqref{eq:encpath} is unaffected if the three forms and
their target are all reoriented this way, since the record product
used one common sign.  In particular a protected form vanishes on
the common kernel of the listed forms of magnitude at most its own.
The same assertion holds for each axis difference in the list.
Write \(F_*\) for the list length, \(O(N/w^{34}+nw)\).

We will scan the list for a basis in order of magnitude.  A basis
with arbitrary correction directions could give an encoding much
longer than \(O(n)\) bits.  Our directions will either come from
signed components, with bounded coordinates, or from a projection
on just \(D\) coordinates, with a product bound on their costs.

\subsection{Signed systems at every prefix}\label{sec:encsigned}

For a signed site \(a\), let \(u[a]\) denote its value on \(u\),
with \(u[0]=0\) for the extra zero vertex.  A signed equation has
the form \(u[a]-u[b]=b_e\).  Its homogeneous equation identifies
two signed sites as above.  In the next lemma \(B\) denotes a
bound on the coefficients of the targets, or on their errors,
as specified in each assertion.

\begin{lemma}[Signed solve]\label{lem:signedsolve}
Process a list of signed equations in order.  Retain an equation
exactly when its endpoints are in different current homogeneous
classes, then impose its homogeneous relation.  There are at most
\(M\) retained equations.  There is a linear procedure producing a
vector \(y\) that solves all retained equations with doubled targets
\(2b_e\).  It has the following properties, with
\(H(M,B)=2(2M+1)B\).
\begin{enumerate}
\item On any prefix on which the original targets are feasible,
\(y\) solves every equation with doubled targets.
\item For integral linear combinations of common parameters, with
each coefficient of each \(b_e\) bounded by \(B\) in absolute value,
each coordinate of \(y\) is an integral linear combination with
coefficient bound \(H(M,B)\).
\item Suppose equations have nondecreasing nonnegative thresholds
\(\tau_e\) and
\[
 |x[a]-x[b]-b_e|\le B\tau_e
\]
on each equation.  At each \(t\ge0\), the vector \(2x-y\) has
supremum distance at most \(H(M,B)t\) from a solution of the
homogeneous equations with \(\tau_e\le t\).  That solution can be
chosen integral when \(x\) and the targets are integral.
\end{enumerate}
For \(s\) equations, preparation takes \(O(s+M^2)\) time.  Given
the retained targets, one solve takes \(O(M)\) time.
\end{lemma}

\begin{proof}
A free component of the original sites has one degree of freedom.
Two signed sites in distinct classes can be given distinct values
by changing a free component.  This includes the case of opposite
signs of the same free component.  Thus each retained equation
reduces the dimension by one and each rejected equation is implied
homogeneously by earlier ones.  On a feasible prefix, subtract
twice any feasible solution from \(y\).  The result satisfies the
retained homogeneous equations in the prefix and hence all of them.
This proves the first assertion once \(y\) has been constructed.

For the construction, use the graph of the retained edges and
their copies with signs reversed on both endpoints and the target.
Different connected components of this graph can belong to the
same homogeneous zero class.  In a pair of opposite free components,
choose opposite roots and give both value zero.  A forced component
either contains the zero vertex or contains a site and its negative.
In the latter case every vertex of the component has a path to its
own negative, since the component is invariant under sign reversal.
One such path fixes twice the value at its starting vertex.
Propagate values from the chosen roots, zero, or these starting
vertices along trees.  Independence of the retained rows gives
consistency for arbitrary targets, and the free roots can be set
as prescribed.  Each value is a sum of doubled targets along a
simple path to a root or zero, or half such a sum along a simple
path to its own negative.  There are only \(2M+1\) signed vertices
including zero.  This proves integrality and the coefficient bound.

For the approximation assertion, use only retained edges through
\(t\).  On these edges the signed differences of \(2x-y\) have
size at most \(2Bt\).  Copy the signed value at a free root to
its class and its negative to the opposite class.  Put zero on
forced components.  The same simple paths bound every change by
\(H(M,B)t\).  This assignment is integral for integral data.
The homogeneous kernel is unchanged by the omitted edges in the
prefix.

During preparation a direct table of class representatives tests
each equation in constant time.  A successful union or sign
conflict can update the whole table in \(O(M)\) time.  Save the
retained edges and the traversal order for propagation.  Tree
traversal and one pin or sign conflict per forced component take
linear time per solve.
\end{proof}

\paragraph{A single map preserving every earlier kernel}
Split each listed form as \(f=g_f+h_f\), where both parts are
signed differences.  For a release take \(h_f\) on the two
designated pins.  For a selected comparison take \(h_f\) to be
the canceling pair already found, and for an axis difference take
\(h_f=0\).  Thus \(h_f\) vanishes on vectors zero on \(S\)
satisfying the earlier releases.  At any prefix, on vectors zero
on \(S\), imposing all the forms of the prefix is equivalent to
imposing just their \(g_f\)'s.  Indeed the release equations are
unchanged there, after which each discarded \(h_f\) vanishes.

Write \(s\) for a \(D\)-vector indexed by \(S\) and \(\iota s\)
for its extension by zero.  Apply Lemma~\ref{lem:signedsolve}
twice, always putting the pin equations first.  In the following
systems the targets displayed are \emph{before} doubling.
\begin{enumerate}
\item Let \(W(s)\) be the solve for
\(u|_S=s\) and \(g_f(u)=-h_f(\iota s)\) for releases only.
\item Let \(Q(s)\) be the solve for
\(u|_S=0\) and \(g_f(u)=-f(W(s))\) for every listed form.
\end{enumerate}
Set \(\mathsf Ls=2W(s)+Q(s)\).  This is an integral matrix with
each entry bounded in absolute value by
\[
 b=2H(M,2)+H(M,4H(M,2))=O(M^2).
\]
Both solves need targets only at retained positions, with each
target obtained by evaluating a constant number of coordinates.
Consequently one application of \(\mathsf L\) takes \(O(M)\) time
after the two preparations.  Store its columns, computed on the
unit vectors in \(O(MD)\) time, for use in forming individual rows.

\begin{lemma}\label{lem:enclift}
For every \(s\), \((\mathsf Ls)|_S=4s\).
If \(x\) satisfies any prefix of the homogeneous list, then
\(\mathsf L(x|_S/4)\) satisfies that prefix too.
\end{lemma}

\begin{proof}
Both identities on the pins follow from their feasibility in the
initial prefixes.  For the second assertion take \(s=x|_S\).
The first system through the prefix has feasible solution \(x\).
Thus \(a=2x-W(s)\) is zero on \(S\) and satisfies the earlier
release equations, so \(h_f(a)=0\) throughout that prefix.  It
follows that
\[
 g_f(a)=f(a)=-f(W(s)).
\]
Therefore \(a\) is feasible for the second system through that
prefix.  Now \(Q(s)-2a=\mathsf Ls-4x\) is zero on the pins and
satisfies every \(g_f=0\) of the prefix.  By the equivalence above
it satisfies every \(f=0\) there.  Linearity proves the claim.
\end{proof}

\subsection{Selecting triangular directions}\label{sec:encdirections}

Scan the original forms again.  We retain pivots \(f_i\), with
directions \(d_i\) and factors \(\kappa_i\ge1\) satisfying
\begin{equation}\label{eq:enctri}
 f_i(d_i)=1,\qquad f_j(d_i)=0\quad(j<i),\qquad
 4\|d_i\|_\infty\le\kappa_i-1 .
\end{equation}
At each prefix the retained pivots will have the same kernel as all
forms of that prefix.  There are two types of steps.

\paragraph{A graph step}
With the pins set to zero, maintain the homogeneous classes of the
\(g_f\)'s already scanned.  If the new \(g_f\) joins different
classes, a vector constant up to sign on one free component and
zero off it can be chosen with \(g_f\)-value one or two.  Divide
by that value.  The resulting \(d\) satisfies every earlier form
and annihilates the current \(h_f\).  Retain \(f\) with direction
\(d\) and \(\kappa=5\), then update the classes.

An important consequence is that this step imposes no new
constraint on \(s\) for the earlier feasible lifts \(\mathsf Ls\).
Indeed if \(\mathsf Ls\) satisfies the earlier forms, then
\(\mathsf Ls-f(\mathsf Ls)d\) satisfies them and the new form
and has unchanged pin values.  Applying Lemma~\ref{lem:enclift}
to this extended prefix shows that \(\mathsf Ls\) itself already
satisfies the new form.

\paragraph{A parameter step}
Otherwise \(f\) vanishes on every vector satisfying the earlier
forms with zero pins.  For a vector \(x\) satisfying the earlier
forms, its difference from \(\mathsf L(x|_S/4)\) is such a vector.
Consequently the new constraint is determined by the row
\(a=f\mathsf L\) on the remaining parameter space.  Initially
that space is all of the \(D\)-dimensional field.  Keep the kernel
of the independent parameter rows accepted so far.  By the graph
step and induction, it consists exactly of the \(s\) for which
\(\mathsf Ls\) satisfies all earlier forms.

Let \(P=\lambda\Pi\), with \(\Pi\) the orthogonal projection onto
this kernel, initially \(P=I\) and \(\lambda=1\).  Both \(P\)
and \(\lambda>0\) are integral.  If \(aP=0\), reject the form,
since it is implied by the earlier ones.  Otherwise set
\[
 p=Pa^{\mathsf T},\qquad h=ap>0,\qquad
 C=1+4b+4Db,\qquad
 d=\mathsf Lp/h,\qquad \kappa=1+C(h+\lambda)/h .
\]
This retains the form with \(f(d)=1\) and \(d\) in the earlier
kernel.  Since \(P^2=\lambda P\), we have
\(p^{\mathsf T}p=\lambda h\) and
\(|p_j|\le h+\lambda\), giving~\eqref{eq:enctri}.  Update
\begin{equation}\label{eq:encprojection}
 P\ \gets\ hP-pp^{\mathsf T},\qquad
 \lambda\ \gets\ h\lambda .
\end{equation}
Dividing the first expression by the second shows that this
removes exactly the direction \(p\) from the projection.  Integrality
is preserved.  Each acceptance reduces the parameter dimension,
so there are at most \(D\) such acceptances.  All forms retained
by either step are independent by~\eqref{eq:enctri}, so
there are at most \(M\) in total.

\paragraph{Testing without expanding every row}
The check \(aP=0\) must be inexpensive on a rejection.  Each entry
of the orthogonal projection has magnitude at most one, by symmetry,
idempotence and the diagonal entries of \(\Pi^2\).  Thus every entry
of \(aP\) is an integer of absolute value at most \(DC\lambda\).
For the current projector keep the numerical vector
\begin{equation}\label{eq:encprobe}
 Y=\mathsf LP(1,B_0,\ldots,B_0^{D-1})^{\mathsf T},
 \qquad B_0=1+DC\lambda .
\end{equation}
For \(D=0\) use \(Y=0\).  Otherwise \(f(Y)=0\) exactly when
\(aP=0\).  For a nonzero polynomial with integer coefficients of
absolute value at most \(B_0-1\), the largest nonzero term at
\(B_0\) strictly dominates the sum of the lower terms in absolute
value.  This gives a constant-time rejection test.  The scalar
\(B_0\) and the powers can be very large.  They are only used
for numerical arithmetic and equality tests, without accessing
their representation.

A successful parameter step forms \(a\) from at most four stored
matrix rows and refreshes~\eqref{eq:encprobe} in \(O(D^2+M)\)
operations including the projection update.  One may store the
successive \(p,h\) and apply~\eqref{eq:encprojection} recursively
to a fresh vector, at \(O(D)\) work per retained update, since
each correction is a dot product and a scalar multiple.  Applying
\(\mathsf L\) uses the two linear solves.  In particular no dense
\(M\)-by-\(D\) multiplication is performed per success.  Preparing
the signed classes, writing all directions and scanning the ordered
list cost in total
\begin{equation}\label{eq:encpcost}
 O(F_* w+M^2+MD+D^3)=O(N).
\end{equation}
Here \(D^3=O(n^{15/8}w^6)\), and the first term includes sorting.

\paragraph{A product bound on the directions}
Let \(G\) be the Gram determinant of the parameter rows accepted
so far, initially one.  It is always a positive integer.  On the
next acceptance, the squared length of the orthogonal component
of \(a\) is \(h/\lambda\).  Orthogonal elimination in the Gram
matrix thus gives \(G'=G h/\lambda\).  Put \(U=D^2C^2\).  The
entry bounds give \(h\le U\lambda\), and therefore
\[
 \kappa G'\le [U+C(U+1)]G .
\]
Multiplying over the parameter steps and using \(G_{\rm final}\ge1\)
bounds the product of their \(5\kappa^2\) by
\((5[U+C(U+1)]^2)^D\) when \(D>0\).  This is \(2^{O(Dw)}\), since
\(b=O(M^2)\) and \(D\le M\).  Each graph step contributes \(125\).
In particular, writing \(s\) for the number of pivots, we have
\begin{equation}\label{eq:encbudget}
 B_s=4\prod_{i=1}^s 5\kappa_i^2
 \ \le\ 4\cdot125^M 2^{6M}
 \ \le\ 2^{13M+2}
\end{equation}
throughout the large branch. To check the slack explicitly, the
round counts give \(D\le 2^{w-3\lfloor w/8\rfloor+2\ell+6}\).
Indeed \(J\le 2^\ell\), the logarithmic factor in the pin bound
is at most \(4\cdot2^\ell\), and \(1+\lfloor2M/r\rfloor\le4M/r\).
For \(D>0\), substitution of \(b\le220M^2\), \(C\le9Mb\) and
\(U\le M^2C^2\) gives
\(\log(5[U+C(U+1)]^2)\le22w+101\le26w\).
Since \(w\ge\ell^4\) and \(\ell\ge1152\), we have
\(26wD\le2^{w-1}\le M\). When \(D=0\) the parameter product is empty.

\subsection{Scaling and rounding with no spread assumption}
\label{sec:encround}

Write \(m_i=f_i(\xi)\) for the positive nondecreasing pivot
magnitudes, and \(B_i=4\prod_{j\le i}5\kappa_j^2\).
A single scale chosen from the smallest input gap could make the
largest scaled coordinate arbitrarily large.  We choose a scale
at each pivot and show that two magnitudes can still be compared
using one common scale at the time the larger is reached.

First run backwards, setting
\[
 u_s=m_s,\qquad u_{i-1}=\min(m_{i-1},u_i/\kappa_i)\quad(i>1),
 \qquad m_0=u_0=u_1/\kappa_1 .
\]
For an empty pivot list simply return zero coordinates.  Otherwise
all \(u_i\) are positive, \(u_i\le m_i\), and
\[
 \kappa_i u_{i-1}\le u_i,\qquad
 u_{i-1}=m_{i-1}\quad\text{or}\quad \kappa_i u_{i-1}=u_i .
\]
Run forwards with \(\alpha_0=4/u_0\) and \(y_0=0\).  Use the
correction operator \(A_i(y,t)=y+(t-f_i(y))d_i\) and compute
\begin{equation}\label{eq:encscale}
 \alpha_i=\min\left(\alpha_{i-1},\frac{4\kappa_iB_{i-1}}{u_i}\right),
 \qquad y_i=A_i(y_{i-1},\alpha_i m_i).
\end{equation}
By triangularity the correction sets the current value and leaves
earlier pivot values fixed.

\begin{lemma}\label{lem:encmargin}
The final vector satisfies \(4\|y_s\|_\infty\le B_s\).
For a protected comparison or listed axis difference \(f\)
oriented positively, \(f(y_s)\ge3\).  For two such forms \(f,g\),
\[
 \mu_f\le\mu_g\quad\Longrightarrow\quad 3f(y_s)\le5g(y_s).
\]
\end{lemma}

\begin{proof}
Use \(\|a\|_* =4\|a\|_\infty\), so
\(|f(a)|\le\|a\|_*\) for every test.  By~\eqref{eq:enctri},
\[
 \|A_i(a,t)\|_*\le\kappa_i(\|a\|_*+|t|).
\]
For the proof define \(x_0=0\), \(x_i=A_i(x_{i-1},m_i)\).
This vector agrees with \(\xi\) on the first \(i\) pivots.
Put \(C_0=0\) and
\(C_i=\kappa_i(C_{i-1}+\alpha_i m_i)\).
We have
\begin{align}
 4\le \alpha_i u_i\le B_i,\qquad
 &C_i u_i\le B_i m_i, \label{eq:encscalars}\\
 \|y_i-a x_i\|_*\le C_i
   &\qquad(0\le a\le\alpha_i), \label{eq:encwhole}\\
 \|y_i-\alpha_i x_i\|_*
   &\le\alpha_i u_i/4 . \label{eq:enctight}
\end{align}
All three hold at \(i=0\).  For~\eqref{eq:encscalars}, the scale
bound follows from~\eqref{eq:encscale} and
\(u_i\ge\kappa_i u_{i-1}\).  Also
\(C_{i-1}u_i\le\kappa_i B_{i-1}m_i\).  Indeed, if
\(u_{i-1}=m_{i-1}\) then \(C_{i-1}\le B_{i-1}\).
Otherwise \(u_i=\kappa_i u_{i-1}\) and \(m_{i-1}\le m_i\).
Substitute this and \(\alpha_i u_i\le4\kappa_i B_{i-1}\)
in the recurrence for \(C_i\).

For the vector estimates, use linearity in the pair of arguments
of \(A_i\), which gives
\[
 y_i-a x_i=A_i(y_{i-1}-a x_{i-1},(\alpha_i-a)m_i).
\]
The norm bound for \(A_i\) and the nonincreasing scales
prove~\eqref{eq:encwhole}.  At \(a=\alpha_i\) the second argument
vanishes.  If the scale is unchanged, the preceding tight bound
times \(\kappa_i\) suffices by the growth of \(u_i\).  If it drops,
then \(u_i=\kappa_i u_{i-1}\) is impossible because
\(\alpha_{i-1}u_{i-1}\le B_{i-1}\).  Hence
\(C_{i-1}\le B_{i-1}\), and~\eqref{eq:encwhole} at the previous
step gives the new error at most
\(\kappa_i B_{i-1}=\alpha_i u_i/4\).
This proves~\eqref{eq:enctight}.  Setting \(a=0\) in
\eqref{eq:encwhole} and using \(u_s=m_s\) gives the final size bound.

Take the last pivot \(i\) with \(m_i\le\mu_g\).
Such a pivot exists since \(g(\xi)>0\) and \(g\) vanishes on
the kernel through \(\mu_g\).  The same prefix forces \(f\)
when \(\mu_f\le\mu_g\).  Hence \(f(x_i)=\mu_f\),
\(g(x_i)=\mu_g\), and all later directions vanish on both forms.
By~\eqref{eq:enctight} and \(u_i\le\mu_g\),
\[
 f(y_s)\le\tfrac54\alpha_i\mu_g,\qquad
 g(y_s)\ge\tfrac34\alpha_i\mu_g\ge3 .
\]
Taking \(g=f\) also proves the margin for each form.
\end{proof}

\paragraph{Integer axes and gap comparison}
For each site set \(v_a=\lfloor y_s(a)+B_s\rfloor\).
The argument of the floor lies in \([0,2^{13M+3})\).
Compare to descending powers of two and subtract on success, storing
each resulting digit.  Thus computing these integers and their digit
arrays costs \(O(M^2)\) time, including generation of the powers.
The two scaling passes also take \(O(M^2)\) time.

A form with two positive and two negative terms changes by strictly
less than two under this rounding, since the common translation
cancels.  Consecutive axis differences obey the same bound.
Lemma~\ref{lem:encmargin} gives \(f(v)\ge2\) in the positive
orientation.  In particular the integer axes are strictly increasing.
For protected \(f,g\) with \(\mu_f\le\mu_g\) it also gives
\[
 3 f(v)<5 g(v)+16,\qquad f(v)\le4g(v).
\]
For the second inequality, \(g(v)\ge2\) and integrality exclude
\(f(v)\ge4g(v)+1\).  Put \(A=2^{2w}\).  The tag \(2^wi+j\)
lies in \([0,A)\) and uniquely identifies \((i,j)\).  Thus the
sums in~\eqref{eq:taggedaxes} are distinct, and a protected gap
changes from \(A f(v)\) by strictly less than \(A\).  Its sign is
unchanged.  Moreover
\[
 \delta_f<A(4g(v)+1)\le9A(g(v)-1)<9\delta_g ,
\]
using \(g(v)\ge2\).  A common shift cancels from every such
comparison.  The perturbation preserved the necessary strict
orders and oriented all necessary ties.  This proves the agreement
on the unmarked labels of each block and~\eqref{eq:encgap}.

Combining the \(O(N\ell)\) stream construction, the \(O(N)\)
comparison selection,~\eqref{eq:encpcost} and the two numerical
passes proves Theorem~\ref{thm:front}.  In particular no
multiplicative cost proportional to the number of streams enters
the encoding.

\section{Fork queries and prefix dictionaries}\label{sec:service}

A sum can have \(\Theta(n)\) digits. Its two summands give a
constant-time test for equality of two specified prefixes, once we
have stored all prefixes of the \(2n\) coordinates. The harder task is
to find \emph{all} the splitters in a table sharing the prefix of a
query. The prefix itself can be much too long to serve as an address.

We first find the most significant position where two keys differ,
their \emph{fork height}. We then construct a dictionary for each
table. It takes a query label and a cut and returns the interval of
matching splitters. Only the stored prefixes must be distinguished
from one another at construction time. A subsequent query can test
a candidate against its actual prefix. This distinction lets us build
each dictionary before we know the queries it will receive.

Call the unmarked labels of one block a \emph{surviving group}.
Write \(M=2n\), \(N=n^2\), and \(K=64(n+1)\). For an integer
\(0\le x<2^K\) and \(0\le h\le K\), set
\[
  \pi_h(x)=\left\lfloor x/2^h\right\rfloor,\qquad
  L_h(x)=2^h\pi_h(x).
\]
Thus the prefix at cut \(h\) specifies the interval
\([L_h(x),L_h(x)+2^h)\). All floors on long integers in this section
are mathematical specifications. We implement them by comparisons
and arithmetic.

\subsection{A common shift and an index of differences}

For the untagged vector \(v\) of Theorem~\ref{thm:front}, set
\[
   a_i^0=2^{2w}v_{X_i}+2^w i,\qquad b_j=2^{2w}v_{Y_j}+j .
\]
We choose one nonnegative integer \(\sigma\) and use the site vector
\(z\) of~\eqref{eq:taggedaxes}, with \(z_{X_i}=a_i=a_i^0+\sigma\)
and \(z_{Y_j}=b_j\).
The key of a label \(p=(i,j)\) is \(z_p=z_{ij}=a_i+b_j\).
Since \(n<2^w\), the tags give distinct keys and order ties
lexicographically. The shift cancels in every comparison of two keys.
The exact copies of the indices in these formulas can be generated
by starting at zero and adding one at each step.

\begin{lemma}\label{lem:fork}
In \(O(N)\) time one can choose \(\sigma\) so that all keys are below
\(2^K\) and the following holds. For two distinct keys \(x,y\), let
\(h\) be the largest cut at which their prefixes differ and
\(g=\lfloor\log |x-y|\rfloor\). Then
\[
                    g\le h\le g+12w .
\]
Within the same preprocessing bound one can support the following
queries on keys given by their labels. Computing \(L_j(x)\) takes
\(O(1)\) time at any cut \(j\). Finding \(h\) takes \(O(\ell)\) time
if the two row indices agree modulo \(w^2\) and the two column indices
agree modulo \(w^2\). In particular this applies within each surviving
group.
\end{lemma}

\begin{proof}
We first describe a table used both before and after the shift.
For any site value \(u<2^K\), start with \(L_K(u)=0\). Going down
from \(j+1\) to \(j\), add \(2^j\) precisely if
\(L_{j+1}(u)+2^j\le u\). Powers are built by doubling. This uses
one exact comparison per digit. At the same time one can save the
residues \(\pi_j(u)\bmod m\) for any fixed word modulus \(m>0\)
by doubling the preceding residue and adding the comparison outcome,
modulo \(m\). A constant number of such passes over the sites costs
\(O(MK)=O(N)\). For a sum \(x=u+v'\), set \(l=L_j(u)+L_j(v')\).
Its lower endpoint is \(l+2^j\) if \(x\ge l+2^j\), and \(l\)
otherwise. This comparison also supplies the carry when adding two
saved residues.

Put \(\lambda=6w\), \(J=2^{\lambda}\), and
\(d_0=\lceil(26n+3+2w)/\lambda\rceil\). Each unshifted site is below
\(J^{d_0}\). We choose the \(d_0\) base-\(J\) digits of \(\sigma\)
to keep the digit \(J-1\) out of every key. At a digit position,
let \(u_i,v_j'\) be the corresponding digits of \(a_i^0,b_j\).
The possible carries from the preceding position in the addition of
three numbers are \(0,1,2\). The multiset of excluded digits at this position is
\[
  J-1-\big((u_i+v_j'+c)\bmod J\big),
   \qquad 0\le i,j<n,\quad c\in\{0,1,2\}.
\]
It has size \(3N<J\). Thus a missing digit exists independently of
all other choices. The final carry is at most two. In particular it
also avoids \(J-1\), and the key is below \(3J^{d_0}<2^K\).

To find a missing digit, start with \([0,J)\) and retain a half in
which the number of excluded digits, with multiplicity, is smaller
than the length. This invariant holds down to a singleton. Test the
left half first. To count exclusions in any interval, reflect it by
\(s\mapsto J-1-s\), then count sums \(u_i+v_j'+c\) in its translates
by \(0,J,2J\), for each \(c\). These translates suffice because the
sums are at most \(2J\). With both digit lists sorted, a count below
a threshold takes \(O(n)\) time. Scan the first list in increasing
order and keep a pointer to the end of the qualifying prefix of the
second list, moving it only to the left. Subtract two such counts
for an interval. The lists may be obtained from saved residues at
aligned cuts. If a copy in an exact cell is wanted, the difference
of the two adjacent aligned lower endpoints divided by the smaller
power gives the digit exactly. Likewise the successive half choices
build the chosen digit by doubling and adding zero or one. Use these
exact digits from high to low, multiplying by \(J\) before adding the
next digit, to assemble the shift. The sorts
and \(\lambda\) half choices cost \(O(nw)\) per position. Since
\(d_0=O(n/w)\), this is \(O(N)\) in total.

Suppose \(x<y\). Equality at cut \(h+1\) implies \(y-x<2^{h+1}\),
so \(g\le h\). For \(h\ge \lambda\), put \(s=\lfloor h/\lambda\rfloor-1\).
The prefixes at cut \((s+1)\lambda\) already differ. The base-\(J\)
digit of \(x\) at position \(s\) is at most \(J-2\). Consequently
\(y-x\ge J^s\), and \(h<(s+2)\lambda\le g+2\lambda\).
For \(h<\lambda\) the claimed bound is immediate.

It remains to get a short interval containing \(h\) without first
searching all \(K\) possible cuts. On each axis form records
\[
              2^K+z_u-z_v
\]
for ordered pairs of sites on that axis whose indices agree modulo
\(w^2\). This modulus divides \(k=w^{40}\). For each first site,
enumerate the second indices in its residue class with stride \(w^2\).
The number of records is \(m=O(n+N/w^2)\). Sort both sets of
records together and save the inverse positions. For each power
of two \(P<m\) and every valid starting index \(a\), store the
floor of the logarithm of the difference between records \(a+P\)
and \(a\), using zero for a zero difference. Each entry takes
\(O(w)\) comparisons by binary search among powers through \(2^{K+1}\).
Also tabulate the largest power of two at most each positive index
distance. The total cost is \(O(mw^2)=O(N)\).

For \(x=a_i+b_j<y=a_{i'}+b_{j'}\), the records
\(2^K+b_j-b_{j'}\) and \(2^K+a_{i'}-a_i\) differ by \(y-x\).
Let their positions be \(u<v\) and take the largest power of two
\(P\le v-u\). The spans \([u,u+P]\) and \([v-P,v]\) cover
\([u,v]\) and overlap. If \(G\) is the larger numerical difference
of the two spans, then \(G\le y-x\le 2G\). Thus the larger stored
logarithm \(g_0\) satisfies \(g_0\le g\le g_0+1\), even if one
span has difference zero. Binary search for the last unequal prefix
in \([g_0,\min(K-1,g_0+12w+1)]\) now takes \(O(\ell)\) time,
using the constant-time lower endpoint computation.
\end{proof}

\subsection{The batch interface}

A table is a sorted array of \(m\) distinct keys from one surviving
group. Its cuts are \(K\) and the first differing positions of
consecutive keys. There are at most \(m\) cuts for \(m>0\), even
if the same position is listed more than once. The empty table can
always be answered directly. A query specifies a table, one of its
cuts \(h\), and a label from its group. The answer is the half-open
interval of array indices whose keys have the query prefix at \(h\).
An empty answer is represented by \([0,0)\).

\begin{theorem}\label{thm:dictionary}
After \(O(N)\) shared preprocessing, a batch of nonempty tables of
lengths \(m_\nu\le B\), with \(B\ge w\),
\(L=\sum_\nu m_\nu\) and \(B^2L\le N\), can be prepared in
\[
                   O\bigl(1+MD+B^3L\bigr)
\]
time. Here \(D\) bounds the number of pins in Theorem~\ref{thm:front}.
Every subsequent query takes \(O(1)\) time. Construction uses only
the shared input data and the tables in this batch.
\end{theorem}

We prove the theorem in three steps. First, two signed graphs give a
short code for each prefix. A disagreement of codes proves a mismatch.
If codes coincide, a large numerical difference can be detected at
one of \(O(D)\) common digit positions. Second, we choose a single
sequence of small coefficients for the batch to separate competing
stored prefixes at those positions. Finally we show how to compute
the addresses of both stored and future keys using a constant number
of word and exact arithmetic operations.

\subsection{From the pinned coordinates to a short list of scales}

Let \(S,\mathcal R,\mathcal E,\mu_f,\delta_f\) be as in
Theorem~\ref{thm:front}. Write
\[
 b=8w+4,\qquad A=2^b,\qquad \Lambda=A^4 .
\]
For cut \(h\), the code \(\gamma_h\) constructed next is a pair of
signed site identifiers. It is supplemented by a common increasing
list of positions \(p_0,\ldots,p_{q-1}\) in \(\{0,\ldots,K-1\}\).
Here a position \(p_i\) refers to a digit in base \(\Lambda\).

\begin{lemma}\label{lem:scalelist}
The codes and the list can be prepared in \(O(N)\) time, with
\(q\le21|S|\). The code of a given label at a given cut is available
in constant time. For keys \(x,y\) in the same surviving group,
\begin{align}
 \pi_h(x)=\pi_h(y)&\quad\Longrightarrow\quad
                 \gamma_h(x)=\gamma_h(y),\label{eq:servsame}\\
 \gamma_h(x)=\gamma_h(y),\quad |x-y|\ge 2^{h+7b}
       &\quad\Longrightarrow\quad
       \lfloor\log_\Lambda |x-y|\rfloor\in\{p_i:0\le i<q\}.
       \label{eq:servlarge}
\end{align}
\end{lemma}

\begin{proof}
We build the two graphs in this proof on the tagged integer sites.
Their event times must reflect the numerical size of a tagged gap
while preserving the order implications in the original certificates.
For \(f\) in \(\mathcal R\) or \(\mathcal E\), use the time
\[
 \tau(f)=
 \left\lceil
 \frac{\max\{\delta_a:a\in\mathcal R\cup\mathcal E,\ \mu_a\le\mu_f\}}{9}
 \right\rceil .
\]
This time is nondecreasing with \(\mu_f\) and
\(\delta_f\le 9\tau(f)\). More importantly, if \(e\) compares two
distinct labels in a surviving group, then
\[
             \mu_f\le\mu_e\quad\Longrightarrow\quad
             \tau(f)\le\delta_e
\]
by~\eqref{eq:encgap} and integrality. The same implication holds for
\(e\) in either list.

Write \(C(c)=2(2M+1)c\) for the bound in
Lemma~\ref{lem:signedsolve}. A graph equation has the form of a
signed difference equated to a target. Its homogeneous version has
target zero. The kernel at time \(\theta\) is the common solution
space of the homogeneous equations through time \(\theta\).
In each graph the signed forest procedure solves the retained equations
with doubled targets. The kernel of a prefix is unaffected by
discarding redundant equations.

\paragraph{The first graph}
Insert the equations \(u_i=z_i\) at time zero for \(i\in S\).
In each release \(f\), split the four terms into two pairs
\(f=f_1+f_2\), with \(f_2\) on pinned sites. Insert
\(f_1(u)=-f_2(z)\) at time \(\tau(f)\). Thus the first kernel at
time \(\theta\) is exactly the set of vectors zero on \(S\) and
annihilating the releases through \(\theta\).
Every target is an integral combination of the \(z_i\), \(i\in S\),
with coefficients of absolute value at most two. The discrepancy
of \(z\) on each equation is at most nine times its time. By
Lemma~\ref{lem:signedsolve}, the doubled solution \(W_1\) has
coefficients bounded by \(C(2)\) in these same pin values. For
every \(\theta\), the vector
\[
                         y_1=2z-W_1
\]
is within \(C(9)\theta\) in maximum norm of an integral vector in
the first kernel at \(\theta\).

\paragraph{The second graph}
Copy every first-graph equation with target zero and its time
unchanged. For every \(f\in\mathcal E\), write \(f=g_f+r_f\)
where \(g_f\) consists of two terms cancelling on the first kernel
at \(\tau(f)\). Such terms exist by Theorem~\ref{thm:front} and
monotonicity of \(\tau\). Insert the signed difference equation
\[
                     r_f(u)=-f(W_1)
                 \quad\text{at time }\tau(f).
\]
Every vector in the second kernel through that time annihilates
\(f\), since it annihilates both \(g_f\) and \(r_f\).

On any copied equation at time \(\theta\), the discrepancy of
\(y_1\) is at most \(2C(9)\theta\). For an added equation, put
\(\theta=\tau(f)\). The same approximation to the first kernel
gives \(|g_f(y_1)|\le 2C(9)\theta\). Hence
\[
 \bigl|r_f(y_1)+f(W_1)\bigr|
   =\bigl|2f(z)-g_f(y_1)\bigr|
   \le (18+2C(9))\theta .
\]
Let \(W_2\) be the second doubled solution and set
\[
 U=2W_1+W_2,\qquad V=4z-U=2y_1-W_2,\qquad
 \Gamma=4C(18+2C(9)).
\]
The second targets have coefficients bounded by \(4C(2)\).
Applying Lemma~\ref{lem:signedsolve} again, each coordinate of \(U\)
is an integral combination of the pin values with coefficients bounded by
\[
                         C_* = 2C(2)+C(4C(2)).
\]
Moreover, \(V\) is within \(\Gamma\theta/4\) of an integral vector
in the second kernel at every \(\theta\). Thus if a four-term form
\(e\) vanishes on this kernel, then \(|e(V)|\le\Gamma\theta\).
For the parameters above,
\[
       4C_*\le\Lambda,\qquad 36+9\Gamma\le\Lambda,\qquad
       K\le A,\qquad 672M\le A .
\]
Indeed \(A\ge1024(n+1)^2\), and the first two left sides are at
most \(2^{20}(n+1)^2\) by substitution.

\paragraph{The code}
At \(\theta=2^h\), replace the two sites of a key by their signed
representatives in the second kernel. A pinned coordinate has
representative zero. Replace a complementary pair by \((0,0)\)
and otherwise sort the two identifiers in a fixed order.
Use the resulting pair as \(\gamma_h\). Two codes are equal exactly
when the two sums agree on every integral vector in the kernel.
In fact each free component is an independent integer variable,
and the canonical pair records the coefficients of those variables,
including multiplicities and signs. Distinct coefficient vectors can
be distinguished by assigning one variable the value one and the
rest zero.

For distinct keys \(x,y\) of the same group, take the comparison
\(e=e_1-e_2+e_3\) of~\eqref{eq:encpath}, so
\(d=\delta_e=|x-y|\). All three selected forms vanish on the
second kernel by time \(d\). If the prefixes agree then \(d<2^h\),
which proves~\eqref{eq:servsame}. The case of identical keys is
immediate.

Conversely, equal codes give \(|e(V)|\le\Gamma 2^h\). If also
\(d\ge2^{h+7b}\), then \(\Gamma 2^h\le d\) and
\[
          |e(U)|\ge 4d-|e(V)|\ge 3d .
\]
By the triangle inequality, at least one \(f\) among
\(e_1,e_2,e_3\) has \(|f(U)|\ge d\).
Since \(f\) vanishes on the second kernel at \(\tau(f)\le\delta_f\),
\[
      d\le |f(U)|\le (4+\Gamma)\delta_f
                       \le(36+9\Gamma)d\le\Lambda d .
\]
This gives a list that works at every cut. For each \(f\in\mathcal E\)
with \(v_f=|f(U)|>0\), mark the position
\(\lfloor\log_\Lambda v_f\rfloor\) and its predecessor when
nonnegative, retaining only positions below \(K\). Use the sorted
union of the marks. The preceding bounds show that it includes
\(\lfloor\log_\Lambda d\rfloor\), proving~\eqref{eq:servlarge}.

\paragraph{Counting the marks}
Each marked position \(j\) has a witness
\(\Lambda^j\le v_f<\Lambda^{j+2}\), expressible using the
\(|S|\) pin values with coefficients of absolute value at most
\(4C_*\le A^4\). Split the positions by residue modulo three.
In a class of \(a\) positions, choose a witness for each position
and form all \(A^a\) sums with multipliers in
\(\{0,\ldots,A-1\}\). These sums are distinct. In increasing
position order, the sum over previously chosen witnesses is
strictly below the next witness. Indeed once the witness at \(j\)
is included, the sum is less than \(A v_f\le\Lambda^{j+3}\).
This also proves the assertion for the next position by induction.
The largest position where two multiplier vectors differ therefore
determines which sum is larger.

On the other hand \(a\le K\le A\), so the coefficients of any sum
in the pin values have absolute value at most \(a A A^4\le A^6\).
There are at most \((2A^6+1)^{|S|}\le A^{7|S|}\) possible sums.
Hence \(a\le 7|S|\), proving \(q\le21|S|\). In particular \(32q\le A\).

\paragraph{Construction cost}
Let \(E=|S|+|\mathcal R|+|\mathcal E|\), so \(Ew=O(N)\).
Sort the two lists together by original magnitude and take running
maxima of the tagged gaps. Assign the maximum at the end of a tie
to the entire tie. Compute its ceiling after division by nine by
carrying the winning gap's residue modulo nine. Site residues are
available by the recurrence in Lemma~\ref{lem:fork}. Subtract the
two sums of residues in the order indicated by the exact comparison.
If the residue of the maximum is \(r\), add the bounded correction
\((-r)\bmod 9\) to its numerical value, then divide exactly by nine.
The correction uses a table of nine exact constants.

Sort the events of each graph by time. Retain the signed
representative arrays at genuine joins, including the initial
array. The two graphs together have at most \(4M\) joins since each
join identifies two previously distinct signed representatives.
Each step can test equality by direct lookup. Even scanning the
whole array of signed vertices to update representatives and solve
for the new offsets at each join costs \(O(M^2)\). Binary search
the saved times for the last join at or before a given threshold,
including all ties. For each selected form one can thus test the
six possible cancelling pairs in the first graph at its assigned
time. For the second graph save the snapshot pointer at each of
the \(K+1\) cuts. A code then needs only two representative reads.

The calculation uses the numerical values of \(U\) alone. The
coefficient vectors in the counting argument need never be built.
For every selected \(f\), \(v_f\le(4+\Gamma)\delta_f<\Lambda 2^K\).
Find its leading position by binary search in a table of powers,
then mark up to two positions in an array of length \(K\).
Scanning this array gives the list and its inverse index. In total
the sorts, searches, updates and tabulations cost
\(O(Ew+M^2+Kw)=O(N)\).
\end{proof}

\subsection{A deterministic address for each stored prefix}

Fix a batch as in Theorem~\ref{thm:dictionary}. For each table, each
of its cuts \(h\), and each ordered pair of keys stored in that
table, make a test. The total number of tests is at most
\[
                     \sum_\nu m_\nu^3\le B^2 L\le N<A .
\]
Queries need not appear in the tests.

Use the parameters
\[
       \epsilon=A^2,\qquad P=A^{12},\qquad
       \rho_h(x)=\pi_h(x)\bmod A^8 .
\]
For a site value \(u\) and a sampled position \(p_i\) put
\[
 d_i(u)=\left\lfloor\frac{A^3u}{\Lambda^{p_i}}\right\rfloor,
 \qquad F_i(x)=d_i(u)+d_i(v')\quad (x=u+v').
\]
Let \(o_h\) be the number of sampled positions with \(4bp_i<h+3b\).
For coefficients \(1\le c_i\le A\), define the residue
\[
                V_h(x)=\sum_{o_h\le i<q} c_i F_i(x)\pmod P .
\]
We take residues in \([0,P)\) and measure distances modulo \(P\)
by the shorter circular distance.

\begin{lemma}\label{lem:servcoeff}
There is a deterministic left-to-right choice of the \(c_i\)
with the following properties.
\begin{enumerate}
\item Whenever two keys have equal prefixes at cut \(h\), their
residues \(V_h\) have distance at most \(\epsilon\), regardless of
whether the pair was tested.
\item If a tested pair at cut \(h\) has unequal prefixes, equal codes
\(\gamma_h\), and equal residues \(\rho_h\), the distance of its
residues \(V_h\) is greater than \(4\epsilon\).
\end{enumerate}
\end{lemma}

\begin{proof}
For \(i\ge o_h\), the value
\(\lfloor A^3 x/\Lambda^{p_i}\rfloor\) depends only on
\(\pi_h(x)\), because \(4bp_i-3b\ge h\).
The two separate site floors in \(F_i(x)\) give this value or one
less. Thus equal prefixes give residues of distance at most
\(qA\le\epsilon\) for every choice of coefficients.

Orient each unequal pair so that \(x>y\) and put \(d=x-y\).
Assign it to step \(i\) if
\[
   p_i=\lfloor\log_\Lambda d\rfloor,\qquad i\ge o_h .
\]
Ignore pairs for which there is no such step. Every pair in the
second assertion is assigned. Indeed its unequal prefixes differ
by a positive multiple of \(A^8\), so
\[
                  d>(A^8-1)2^h\ge 2^{h+7b}.
\]
Lemma~\ref{lem:scalelist} supplies the position, and
\(d<2^{4b(p_i+1)}\) implies \(4bp_i\ge h+3b\).

Consider a test assigned to step \(i\). The integer
\(\Delta=F_i(x)-F_i(y)\) differs from \(A^3d/\Lambda^{p_i}\)
by less than two, by the four separate roundings. Consequently
\[
   A^3-2<\Delta<A^7+2,\qquad 2A\Delta<P.
\]
At every later step \(j>i\), the two keys contribute a difference
before multiplication of absolute value at most
\[
                  T'=(\Delta+2)/\Lambda+2 .
\]
Let \(\beta\) be the current residue of the difference, using just
the terms \(o_h\le j<i\). Whatever the later choices, a final
distance at most \(4\epsilon\) would put \(\beta+c_i\Delta\)
within \(R'=4\epsilon+qAT'\) of a multiple of \(P\).
We have
\[
      2R'\le 12A^2+2(\Delta+2)/A^2<\Delta
\]
since \(q\le A\), \(A\ge1024\), and \(\Delta>A^3-2\).
Now \(\Delta\le \beta+c_i\Delta<3P/2\). The only possible multiple
is \(P\), and the only possible coefficient is
\begin{equation}\label{eq:servban}
                  \left\lfloor
           \frac{P-\beta+\lfloor\Delta/2\rfloor}{\Delta}
                  \right\rfloor .
\end{equation}
Indeed the distance from \(c_i\) to \((P-\beta)/\Delta\) would be
strictly less than \(1/2\).

Each assigned test therefore excludes at most one coefficient,
and ignoring exclusions outside \([1,A]\) is harmless. Choose a
missing coefficient by the same multiplicity bisection as in
Lemma~\ref{lem:fork}, now on \([1,A+1)\). There are fewer than
\(A\) tests in the whole batch. Each choice protects the tests
assigned to its step for every completion of the sequence. This
proves both properties, including the case of an empty sequence.
\end{proof}

For each key \(x\) in a table at cut \(h\), write to the three
addresses
\[
 \left(\gamma_h(x),\ \rho_h(x),\,
       \big(\lfloor V_h(x)/\epsilon\rfloor+j\big)
                                      \bmod (P/\epsilon)\right),
                     \qquad j=0,1,2 .
\]
The physical publication serial, the local table number and the cut
are also part of the address.
A query reads just the address for \(j=1\). Think of a circle of
\(P/\epsilon\) consecutive intervals of length \(\epsilon\).
Points at distance at most \(\epsilon\) lie in the same or
neighboring intervals. Their three writes therefore include each
other's middle address whenever the first two components agree.
Conversely, an overlap of the two triples requires the interval
indices to differ by at most two modulo \(P/\epsilon\), giving
distance at most \(3\epsilon\). By Lemma~\ref{lem:servcoeff},
all stored keys writing to any one address have the same prefix.

In each location store the numerical endpoints
\(L_h(x),L_h(x)+2^h\) and the index interval of this prefix in
the table. Equal prefixes give identical data. A query for a prefix
that occurs in the table agrees with a stored representative in
the first two address components by~\eqref{eq:servsame} and the
definition of \(\rho_h\). The first part of
Lemma~\ref{lem:servcoeff} guarantees a hit. A query for an absent
prefix might still read an occupied location. Test its key against
the two stored numerical endpoints, returning the empty interval
on rejection or when the location is empty. The returned answer
is therefore exact even for queries chosen after construction.

\subsection{Implementing the addresses and paying for a batch}

\begin{proof}[Proof of Theorem~\ref{thm:dictionary}]
The two preceding lemmas prove correctness of the lookup scheme.
We account for the work of choosing the coefficients and obtaining
the numerical quantities used by the scheme.

\paragraph{Once for the input}
Save \(\pi_h(u)\bmod A^8\) at each site and cut. For each site
also apply the descending recurrence of Lemma~\ref{lem:fork} to
\(A^3u\), with modulus \(P\), starting at position \(K+3b\).
Reading this array at \(4bp_i\) gives \(d_i(u)\bmod P\), using
zero above the prepared range. This pass costs \(O(M(K+3b))=O(N)\).
All \(o_h\) can be tabulated by a simultaneous scan of the cuts
and positions. The power and residue tables and the two graphs
are shared unchanged by all batches.

\paragraph{Once for the batch}
For each test, determine its orientation by one comparison. For a
positive difference, binary search in the powers of two to find
its leading bit, then use word division by \(4b\) to obtain its
base-\(\Lambda\) position. The inverse index and \(o_h\) determine
the assigned step, if any. Scatter the tests into lists indexed
by these steps, so each test is inspected at only one step of the
coefficient construction.

For every site value \(u\) maintain the array
\[
          P_i(u)=\left(\sum_{j<i} c_j d_j(u)\right)\bmod P,
             \qquad 0\le i\le q.
\]
At step \(i\), all entries through \(i\) are known. The contribution
of this site to the current cut-dependent residue is
\((P_i(u)-P_{o_h}(u))\bmod P\) for \(i\ge o_h\).
Thus the difference residue \(\beta\) of~\eqref{eq:servban} needs only
a constant number of partial sum reads.
The slope \(\Delta\) is recovered by subtracting the two sums of
the site windows modulo \(P\), because \(0<\Delta<P\).
In particular, the division in~\eqref{eq:servban} is on bounded
words. After choosing \(c_i\), extend all arrays by one entry using
\[
             P_{i+1}(u)=
             \big(P_i(u)+c_i(d_i(u)\bmod P)\big)\bmod P .
\]
When \(q=0\) all partial sums are zero and no site arrays are needed.

With \(a_i'\) tests assigned to this step, finding the exclusions
and choosing a missing coefficient costs \(O(b(1+a_i'))\)
by scanning the exclusions on each bisection. The site updates
cost \(O(M)\). Including the initial search for the positions
and the scatter, the total is
\[
        O\left(1+w\sum_\nu m_\nu^3+(M+w)q\right)
                  =O(1+B^3L+MD),
\]
since \(w\le B\), \(b=O(w)\), and \(q\le21|S|\).
The total work at the sites is proportional to the number of
sampled positions, even when the tables use many different cuts.
If \(q=0\), retain two empty array headers and interpret each
partial sum as zero. This case takes constant time per batch.

\paragraph{Populating and reading the tables}
At \(i=q\) the same subtraction gives the final residue for any
site and cut. Two sites give \(V_h(x)\). The low residue \(\rho_h(x)\)
is obtained from two saved residues and the carry comparison, and
the graph code from two representatives. All address components
thus take constant time. Each of the at most \(m_\nu\) cuts can
be found using Lemma~\ref{lem:fork}. Even a fresh scan of the
table for each stored key at each cut to find the index endpoints
costs only \(O(m_\nu^3)\) per table. The writes fit the preceding
bound. Each table retains a pointer to the partial sums of its
own batch for the lifetime of the table.

Index the zero representative by zero and the two signs of each
site by consecutive integers from one through \(2M\).
The two residue components in an address are below \(2^{8b}\)
and \(2^{10b}\), respectively. Intermediate products in the residue
calculations are below \(8P^2\), and hence have \(O(w)\) bits.
Table identifiers
and cuts are polynomially bounded. A constant-length tuple of these
indices therefore addresses a sparse direct array. Only the entries
written and probed cost time. In particular, no pass over the
address universe or over the set of possible queries is required.
\end{proof}

\section{Adaptive rank queries on a sum grid}\label{sec:search}

The short tables have fewer than \(B\) entries. Binary search costs
\(O(\log B)\) per visit, which would give back the logarithm that
we are trying to save. We shall spend \(O(\log B/\ell)\) on an
ordinary visit and charge all exceptional work to a single
\(O(N)\) bound. The guarantee holds even when the next request
depends on all the preceding answers.

The search makes a prediction and checks it against the endpoints of
a prefix interval. A failed check triggers binary search. We remember
the failure in two ways. Within the table, changing a branch preference
lets us pair failures into gaps between sums. Across tables, recording
the height at both coordinates of the query limits the incidence of
those gaps in any one row or column.

\subsection{The search problem}

Use the shifted integer keys \(z_{ij}=a_i+b_j\) of
Lemma~\ref{lem:fork}, with \(0\le z_{ij}<2^K\).
For a cut \(h\) write
\[
 \pi_h(x)=\lfloor x/2^h\rfloor.
\]
This denotes a prefix. The associated interval has length \(2^h\) and
lower endpoint \(L_h(x)=2^h\pi_h(x)\). For distinct keys \(x,y\), their
\emph{fork height} is the unique \(h\) with
\(\pi_{h+1}(x)=\pi_{h+1}(y)\) and \(\pi_h(x)\ne \pi_h(y)\).
We use two properties of the representation.

\begin{enumerate}
\item We can find the fork height of two distinct keys in the same
group in \(O(\ell)\) time. For \(g=\lfloor\log |x-y|\rfloor\),
Lemma~\ref{lem:fork} gives
\begin{equation}\label{eq:search-gap}
               g\le h\le g+12w .
\end{equation}
\item A nonempty table \(T\) stores keys \(s_0<\cdots<s_{m-1}\) from
one group, with their labels. Let \(H_T\) consist of \(K\) and all fork
heights of adjacent keys. At \(h\in H_T\), the dictionary of
Theorem~\ref{thm:dictionary} returns the interval of indices
\[
 I_h(z)=\{u:\pi_h(s_u)=\pi_h(z)\}
\]
for any query \(z\) from the group. It detects the empty interval.
We allow \(O(\ell)\) time per such operation.
\end{enumerate}

All intervals of indices are half-open. We use the lower endpoint of a
numerical prefix interval only in comparisons. To obtain it, add the
stored high parts of the two sites at cut \(h\), then add \(2^h\) if the
two remainders sum to at least \(2^h\). Thus neither a floor operation on
an exact register nor a conversion of a numerical prefix to an address is
needed.

\begin{theorem}[Adaptive rank queries]\label{thm:search}
Let \(N=n^2\) and \(B=2^{\lceil w/\ell\rceil}\), in the large input
regime. Consider any interleaving of nonempty table publications
and \(V\) visits. A visit specifies a published table and a query
label from its group, or the distinguished empty table.
Tables have length less than \(B\), and their total length
over all publications is at most \(W\), where
\[
                  Ww^{20}\le N,\qquad WB^8\le N .
\]
Each query label occurs in at most \(w^4\) visits. A table identifier
fits in a word and always refers to the same ordered array. The table
retains its state across visits. Given the access operations above,
all ranks can be returned online, deterministically, in total time
\begin{equation}\label{eq:search-work}
 O\left(N+V\left(\ell^2+1+
       \left\lceil\frac{\lceil w/\ell\rceil}{\ell}\right\rceil\right)\right).
\end{equation}
This includes the search structures for the nonempty tables, all
corrections and their updates. The cost of building the prefix
dictionaries and the shared numerical index is accounted for separately.
At most \(3N/w^{20}\) visits require correction.
\end{theorem}

We give the algorithm first, then bound the number of corrections over
the whole computation. An empty table requires no search structure and
returns zero immediately.

\subsection{Local preferences and shared positions}

Consider the binary trie of a nonempty table, suppressing unary
vertices. A branch at height \(h\) with parent prefix \(p\) has two
nonempty children with prefixes \(2p\) and \(2p+1\) at cut \(h\).
The last leaf of the left child and first leaf of the right child
are consecutive in numerical order. Conversely, each adjacent pair
identifies exactly one such branch. There are \(m-1\) branches, and
their heights are precisely the elements of \(H_T\) other than \(K\).

A branch has a preferred child, initially the left child, and a parity
flag, initially even. Taking the preferred child first at every branch
defines a total order on leaves by depth-first traversal. Between two
different leaves the winner in this order is the one in the preferred
child of their lowest common ancestor. These branch states belong to
the table.

The second state is shared across all tables. For every row site and
every column site keep a counter at each height \(0\le h<K\), initially
zero. A site \emph{learns} \(h\) when the counter reaches
\[
                       f=\lceil n/w^{160}\rceil .
\]
Keep the learned heights of each site in strictly decreasing order.

Let \(z=z_{ij}\) be the query key. Round a height \(u\le K\) upwards by
\[
                    c_T(u)=\min\{h\in H_T:h\ge u\}.
\]
For each of the two sites of \(z\), find the last learned height \(u\)
in its list for which \(I_{c_T(u)}(z)\) is nonempty. The successful tests
form an initial segment since increasing the cut coarsens the prefix.
Use \(c_T(u)\) for the answer at that site, or \(K\) if no test succeeds.
Let \(d\) be the smaller of the two answers. The interval \(I_d(z)\)
is nonempty since \(I_K(z)\) is the whole table. Predict its first leaf
in the preference order, say \(s_v\).

If \(s_v=z\), return \(v+1\). Otherwise, find their fork height \(h\).
Obtain the parent interval
\[
                [L,R)=I_{c_T(h+1)}(z)=I_{h+1}(z).
\]
Indeed \(s_v\) belongs to \(I_{h+1}(z)\). If an additional leaf were
admitted by rounding, its fork with \(s_v\) would have height in
\([h+1,c_T(h+1))\). This height would be in \(H_T\), a contradiction.
Here the known match before rounding is essential.

Put \(\alpha=L_h(z)\). The rule for returning the rank is
\[
\begin{array}{ll}
  L & \text{if } s_L\ge \alpha+2^h,\\
  R & \text{if } s_{R-1}<\alpha,\\
  \text{binary search in }T & \text{otherwise}.
\end{array}
\]
In the third case record a \emph{failure} at the branch of height \(h\)
with parent prefix \(\pi_{h+1}(z)\). On the first, third and subsequent
odd-numbered failures at this branch, set its preference to the child
of \(z\). On even-numbered failures leave its preference unchanged.
Toggle the parity flag on each failure. Increment the two counters for
row \(i\) and column \(j\) at height \(h\), inserting \(h\) in a site's
list if the counter reaches \(f\). A successful visit changes no state.

\begin{lemma}\label{lem:search-failure}
The procedure returns the correct rank. Every failure occurs at a
branch where the query takes the nonpreferred child, at a height
previously learned by neither query site.
\end{lemma}

\begin{proof}
An exact match gives the rank \(v+1\) by strict order. Otherwise the
parent interval contains \(s_v\) in the half opposite \(z\). If all
its keys are above or all below the half of \(z\), the two endpoint
tests give the appropriate rank. The keys outside the parent interval
are already on their respective sides of \(z\). In the remaining case
both halves contain stored keys and binary search gives the rank.

In this last case, since \(s_v\in I_d(z)\), we have \(h<d\). Both
halves of the parent lie within the numerical prefix interval at \(d\).
A stored key in
the half of \(z\) would precede \(s_v\) in the preference order if
that half were preferred. Hence the branch prefers the other half.
Also \(h\in H_T\), so \(c_T(h)=h\), and \(I_h(z)\) is nonempty. Had
either site learned \(h\), the selection rule would give \(d\le h\).
\end{proof}

\begin{figure}[htbp]
\centering
\begin{tikzpicture}[x=.64cm,y=.65cm,font=\small]
\fill[accent!11] (0,0) rectangle (8,1.5);
\fill[detail!3] (8,0) rectangle (16,1.5);
\draw[quiet] (0,0)--(16,0);
\draw[quiet,densely dotted] (8,-.1)--(8,2.55);
\foreach \x in {0,8,16}{
  \draw[quiet] (\x,-.12)--(\x,.12);
  \node[below,text=quiet] at (\x,-.13) {\(\x\)};
}
\foreach \x in {3,5,10,12}{
  \fill[ink] (\x,0) circle (2pt);
  \node[above,text=ink] at (\x,.09) {\(\x\)};
}
\node[text=accent] at (4,1.12) {left half};
\node[text=detail] at (12,1.12) {right half};
\draw[accent,thick,->] (6,2.3)--(6,1.57);
\draw[detail,thick,->] (11,2.3)--(11,1.57);
\node[above,text=accent] at (6,2.3) {second query \(6\)};
\node[above,text=detail] at (11,2.3) {first query \(11\)};
\draw[quiet!65,densely dotted] (6,0)--(6,-1.32) (11,0)--(11,-1.32);
\draw[ink,|<->|] (6,-1.36)--(11,-1.36)
  node[midway,fill=white,inner sep=2pt] {gap \(5\)};
\end{tikzpicture}
\caption{Two failed predictions at the same branch. The table stores
\(3,5,10,12\). Suppose neither query has a learned restriction and
all preferences start on the left. Query 11 predicts 3 and changes
the root preference to the right. Query 6 then predicts 10. Both
queries require correction. Their pair has fork height 3 and gap
scale 2.}
\label{fig:pair}
\end{figure}
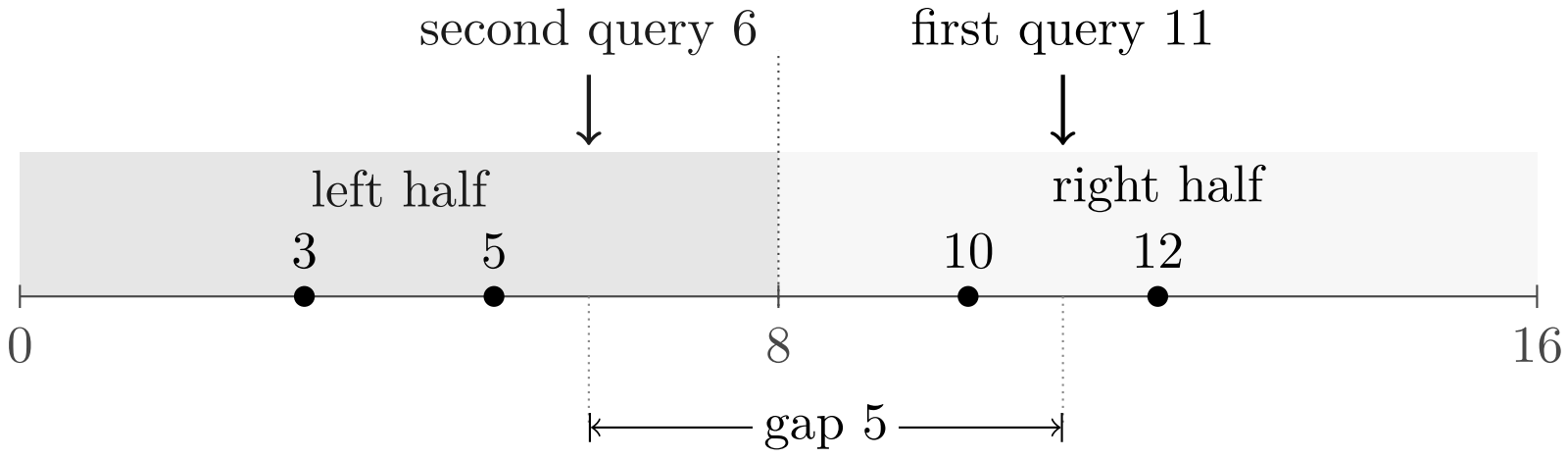

Thus an odd-numbered failure simply flips the preference bit. The
counters never exceed \(f\). At each branch, pair
failures in chronological order, the first with the second, the third
with the fourth, and so on. No intervening operation at another branch
changes this branch's preference. Thus the two labels of a pair take
opposite children and their sums have exactly the branch's fork height.
Figure~\ref{fig:pair} illustrates one such pair. There is at most
one unpaired failure per branch. Pairing is used only
for analysis, so no list of past failures is needed.

\subsection{A counting bound across all gap scales}

For each scale we know how often a row or column can occur. We
cannot simply sum these bounds, since the integer keys can have
linearly many occupied scales. The lemma below exploits additivity
to bound the total directly. A larger \(p\) improves the bound. The
limit on \(p\) comes from the need to distinguish the \(p^2\) ways
to realize a given gap inside a tuple.

\begin{lemma}[Packing pairs of sums]\label{lem:search-packing}
Let \(z_{ij}=a_i+b_j\) be any \(n\)-by-\(n\) grid of integer sums with \(n\ge1\).
For each integer \(g\ge0\) let \(E_g\) be a finite multiset of pairs
of cells \((\lambda,\mu)\) with
\[
                 2^g\le |z_\lambda-z_\mu|<2^{g+1}.
\]
In each \(E_g\), counting both endpoints with multiplicity, suppose a
cell occurs at most \(C\) times and each row and each column occurs at
most \(\Delta\) times. For every positive integer \(p\) satisfying
\(12p^2\Delta\le n\),
\begin{equation}\label{eq:search-packing}
            p\sum_g |E_g|\le 12n^2 C(\lfloor\log n\rfloor+1).
\end{equation}
\end{lemma}

\begin{proof}
We first bound the number of scales at which a neighborhood can double.

Consider the \(U=n^{2p}\) tuples of \(p\) row indices and \(p\) column
indices, ordered and with repetitions allowed. Give each tuple \(u\)
the value
\[
 v(u)=\sum_{r=1}^p a_{i_r}+\sum_{s=1}^p b_{j_s}.
\]
Tuples remain distinct even if their values coincide. Let \(m_g(u)\)
be the number of tuples with values at distance strictly less than
\(2^{g-1}\) from \(v(u)\), including \(u\) itself. Mark \(u\) at
scale \(g\) when
\[
             \lfloor\log m_{g+3}(u)\rfloor>
             \lfloor\log m_g(u)\rfloor .
\]
If two tuple values differ by a gap in scale \(g\), their balls at
scale \(g\) are disjoint. Both balls lie in the ball at scale \(g+3\)
about either tuple, since \(2^{g+1}+2^{g-1}<2^{g+2}\).
For the tuple with smaller count at scale \(g\) (either one in a tie),
the count therefore at least doubles. That tuple is marked.
Let \(F_g\) be the number of marked tuples at scale \(g\). Telescoping
the nondecreasing integer logarithms separately in the three residue
classes of \(g\) modulo three gives
\begin{equation}\label{eq:search-doubling}
                  \sum_g F_g\le 3U\lfloor\log U\rfloor .
\end{equation}

\paragraph{Lifting a gap to tuples}

Regard pairs of cells as edges. Fix one edge occurrence in \(E_g\)
and one of the \(p^2\) slots \((r,s)\), a row position and a column
position. From each starting tuple form two outputs by overwriting this slot with the
first and second endpoint, respectively. Their values differ by the
edge gap. This remains true if the two cells share a row or a column.
Charge each marked output once for this construction, giving at least
\(U\) charges before discards.

\paragraph{Recovering the two positions}

Call a slot occupied if its cell is an endpoint in \(E_g\). Discard a
charge if a slot other than \((r,s)\) is occupied in the output.
For a fixed overwrite, a disjoint slot uses two free indices. There are
at most \(n\Delta\) endpoint occurrences by the row bound, so this slot
is occupied for at most a fraction \(n\Delta/n^2\) of the \(U\)
starting tuples. A slot sharing one position has one free index
and the corresponding row or column contains at most \(\Delta\)
endpoint occurrences. Its fraction is at most \(\Delta/n\) as
well. The number of discarded charges for this overwrite is at most
\[
              U(p^2+2p)\Delta/n\le U/4.
\]
There are two overwrites, leaving at least \(U/2\) charges per edge
and slot.

Conversely a charged output after discards identifies the overwritten
slot uniquely, as it is the only occupied slot. There are at most
\(C\) possible endpoint occurrences for the cell in this slot. Each
allows \(n^2\) choices of the original two indices. Hence
\[
                 \tfrac12 U p^2|E_g|\le n^2 C F_g.
\]
Sum over \(g\), apply \eqref{eq:search-doubling}, and use
\(\log U=2p\log n\) to obtain \eqref{eq:search-packing}.
\end{proof}

\begin{corollary}[Concentration at one scale]\label{cor:concentrate}
Suppose \(n\) is even and all cells of an \(n\times n\) integer sum
grid are paired off, with distinct values in each pair. Then some
row or column contains \(\Omega(n/(1+\log n)^2)\) endpoints whose
pairs have gaps in a single interval \([2^g,2^{g+1})\).
\end{corollary}

\begin{proof}
Group the pairs by gap scale, and let \(\Delta\) be the greatest
number of endpoints in one row or column at one scale. Put
\(p=25(1+\lfloor\log n\rfloor)\). If \(12p^2\Delta\le n\), then
Lemma~\ref{lem:search-packing} with \(C=1\) gives
\[
          p\,n^2/2\le 12n^2(1+\lfloor\log n\rfloor),
\]
a contradiction. Hence \(\Delta>n/(12p^2)\).
\end{proof}

The conclusion fails for general integer matrices, even with distinct
entries of \(O(n)\) bits. Partition the cells into the \(n\) cyclic
diagonals \(j-i\equiv g\pmod n\), \(0\le g<n\), and pair off the cells
of each diagonal arbitrarily. Number the pairs by \(k\) and assign
the two entries of pair \(k\) on diagonal \(g\) the values
\(2^{n+1}k\) and \(2^{n+1}k+2^g\). Every row and column now contains
exactly one endpoint at each scale.

For the search problem the pairing is partial, repeated cells are
allowed, and the bound on the number of endpoints at one scale is
enforced by the algorithm. We use the packing lemma in the reverse
direction to bound the size of this pairing.

\begin{corollary}\label{cor:search-mistakes}
Under the hypotheses of Theorem~\ref{thm:search}, the total number
of failures is at most \(3N/w^{20}\).
\end{corollary}

\begin{proof}
Group the paired failures by the gap scale \(g\) of their query sums,
pooling all tables and all times. A label fails at most \(w^4\) times,
so \(C=w^4\) suffices. For fixed \(g\), the height of a paired
failure has at most \(12w+1\) possibilities by \eqref{eq:search-gap}.
Each site can fail at each such height at most \(f\) times by
Lemma~\ref{lem:search-failure}. Thus
\(\Delta=(12w+1)f\) suffices.

Take \(p=w^{30}\). In the large regime \(w^{160}\le n\), so
\(f\le 2n/w^{160}\) and
\(12p^2\Delta\le 312n/w^{99}\le n\).
Lemma~\ref{lem:search-packing} bounds the number of pairs by
\(12Nw^5/w^{30}=12N/w^{25}\le N/w^{20}\).
The total number of branches is at most the sum of the published table
lengths, at most \(W\le N/w^{20}\). Each contributes at most one
unpaired failure. This proves the claim, with no restriction on the
order in which the queries or tables are chosen.
\end{proof}

\subsection{Implementing a visit}

We now bound the cost of finding the predicted leaf and of changing the
state. Table data are indexed by the table identifier and local indices.
A repeated publication of the same identifier retains its preferences
and parity flags. Shared site counters and learned lists persist across
all publications.

On the first visit to a nonempty table, copy its \(m\) splitter labels
into two arrays of row and column indices at a permanent offset determined
by the identifier. Build its height and preference tables and set a flag.
No earlier correction can concern that identifier. The site histories,
on the other hand, already include corrections at other tables.
Subsequent visits load the offset and length from the header in constant
time. In particular, a visit to a different table between two visits
to this one does not require recopying the labels.

\paragraph{Rounding a height}
Use the prefix search principle of the \(x\)-fast trie
\cite{willard1983} on the small universe of \emph{heights}.
For each \(0\le r\le w+7\), store the occupied dyadic intervals of
length \(2^r\) meeting \(H_T\). For an interval with left endpoint \(b\)
record the least element of \(H_T\) at least \(b+\lfloor 2^r/2\rfloor\),
using \(K\) if none exists. Generate these entries by enumerating
the ancestors of each member of \(H_T\) and scanning \(H_T\) for each
value to be stored. This takes \(O(m^2w)\) time, allowing repeated
writes of the same value. The interval number, level and table
identifier form a sparse direct address.

For \(u\le K\), binary search for the smallest \(r\) such that the
interval containing \(u\) is occupied. The top interval suffices since
\(K<2^{w+7}\). If \(r=0\), then \(u\in H_T\). Otherwise the half
containing \(u\) has no member of \(H_T\), so the recorded successor of
the midpoint is also \(c_T(u)\). This takes \(O(\ell)\) time.
All divisions here are on bounded integer indices.

\paragraph{Site histories}
Initialize the \(2nK=O(N)\) counters to zero. At each site the sum
of the counters is at most \(nw^4\) since only \(n\) labels use that
site. Its learned list has length at most
\[
                         nw^4/f\le w^{164}.
\]
Thus the two binary searches make \(O(\ell)\) rounded prefix probes,
taking \(O(\ell^2)\) time in total. Store the lists in arrays.
An insertion can shift the entire current list, at cost
\(O(w^{164})\). This charge is covered by the \(f\) increments of
the particular counter that triggered the insertion, since
\(n\ge w^{324}\) in the large regime. These sets of increments are
disjoint, and there are two increments per failure. Including the
ordinary counter updates, the total work after initialization for
maintaining the lists is linear in the number of failures.

\paragraph{Comparing preferences}
For \(1\le k<m\), store the fork height of \(s_{k-1},s_k\).
Index the corresponding branch state by \(k\). For each \(u<v\)
precompute the index of the largest height in gaps \(u+1,\ldots,v\).
This maximum is unique. Indeed, \(s_u,s_v\) lie in opposite halves of
their common branch, and the sorted subarray crosses the boundary
between those halves exactly once. All other adjacent forks in that
subarray have smaller height. The index therefore locates the preference
flag that compares leaves \(u,v\). Compute these indices in \(O(m^2)\)
time by extending the right endpoint for each fixed left endpoint.
Obtaining the adjacent heights costs \(O(m\ell)\) by
Lemma~\ref{lem:fork}. A subsequent preference comparison takes
constant time. On a failure the pair \(L,R-1\) straddles the relevant
branch, so the same index also locates the flag to update.

\paragraph{Range winners}
Put
\[
   d_* = 2\left\lceil\frac{\lceil w/\ell\rceil}{\ell}\right\rceil .
\]
Then \(d_*\le w\) and \(w^{d_*}\ge B\), since
\(\log w\ge\ell-2\) in the large regime.
For \(u=w^r\), \(0\le r\le d_*\), store the winning leaf of every
complete window
\[
          [iu,(i+j)u)\subseteq[0,m),\qquad 1\le j\le w .
\]
Fill these entries in order of increasing \(r\), and within each
level in order of increasing \(j\). A one-unit window is a leaf
when \(r=0\) and otherwise is a \(w\)-unit window at the previous
level. For \(j>1\), compare the winner of the first \(j-1\) units
with the winner of the last unit. Thus each entry takes constant time.
The initialization costs \(O((d_*+1)w(m+1))\) per table, even allowing
a loop over all \(m+1\) starts at each level.

To retrieve the winner of an arbitrary nonempty interval, begin in
units of size one. If the interval comprises at most \(w\) units, use
one lookup. Otherwise take its initial part through the next multiple
of \(w\) units and its final part from the last multiple strictly
before the right endpoint. These two parts are disjoint, each of
length at most \(w\) units, and the remaining interval consists of
complete units at the next level. Accumulate the winner of the parts
already removed and continue on that interior if nonempty. This takes
\(O(1+d_*)\) time.

Suppose the preference at gap \(k\) changes. A comparison can change
only between leaves on opposite sides of \(k\). Therefore only windows
straddling \(k\) can require a new winner. At unit size \(u\), all
their starting indices \(i\) lie in
\[
           \lfloor k/u\rfloor+1-w \ \le i\le\ \lfloor k/u\rfloor .
\]
Recompute the complete windows with these starts in the initialization
order, ignoring negative starts. A dependent entry outside this set
is still correct, and one inside it has already been repaired.
There are at most \(w^2\) entries per level, for a total of
\(O((1+d_*)w^2)=O(w^3)\) time per repair. The level indices can be
updated by successive word divisions by \(w\). Even the largest
unit size fits a word since
\(d_*\log w\le 2(\lceil w/\ell\rceil+\ell)=O(w)\).
All window indices are polynomially bounded, as are the addresses
used for gap pairs.

\begin{proof}[Proof of Theorem~\ref{thm:search}]
Lemma~\ref{lem:search-failure} proves correctness on each visit,
and all state changes use information already available at that visit.
The initialization work per nonempty table is \(O(B^3)\), using
\(m,w\le B\) and \(d_*\le w\). There are at most \(W\) such tables
counting repeated publications, so this contributes
\(O(WB^3)=O(N)\). The shared state takes \(O(N)\) work to initialize.

The two site searches, a final interval lookup, the range winner,
the fork computation and the rounded parent lookup together cost
\(O(\ell^2+1+d_*)\) per visit. A failure adds a binary search
costing \(O(1+\log B)\), a possible repair costing \(O(w^3)\), and
the amortized constant cost of the history updates. By
Corollary~\ref{cor:search-mistakes} these extras sum to \(O(N)\).
This proves \eqref{eq:search-work}. In particular, for
\(V\le N(124t\ell+60\ell)\) and \(t^2\le\ell\), the visit term is
\(O(Nw/t)\), since
\(t^2\ell(\ell^2+1+w/\ell^2)=O(\ell^4+w)=O(w)\).
\end{proof}

\Needspace{34\baselineskip}
\section{The sorting algorithm and its running time}\label{sec:assembly}

The integer keys are used only to sort the unmarked part of each
block. The algorithm switches back to the original sums when it
restores the marked labels and merges streams. This is why the
encoding need only preserve order within each surviving group.
The issue in composing the searches is temporal. Each query has to
be answered using only tables built earlier, although its answer
can determine which table is built next.

\begin{figure}[ht]
\noindent\begin{minipage}{\linewidth}
\hrule height .65pt\vspace{5pt}
\textsc{Algorithm 1.}\enspace Sorting \(X+Y\) on the real RAM
\par\vspace{5pt}\hrule height .35pt\vspace{3pt}
\small
\begin{enumerate}[label=\arabic*.,leftmargin=1.65em,itemsep=3pt]
\item Compute \(w,\ell\). If \(n=0\) or \(\ell<1152\), comparison-sort
all labels by \((x_i+y_j,i,j)\), write the result and stop.
\item Construct the streams, blocks, marked labels and integer axes
of Theorem~\ref{thm:front}. Retain the exceptional stream. Remove the
marked labels from each ordinary block, saving them with their block.
\item Shift the integer keys and build the common data of
Lemma~\ref{lem:fork} and Theorem~\ref{thm:dictionary}.
Initialize the site counters and the directory index.
\item Start one copy of the algorithm in
Proposition~\ref{prop:controller} on each nonempty surviving group.
Until they have all finished, perform the following operations in order.
\begin{enumerate}[label=(\alph*),itemsep=2pt]
\item Serve the active rank requests sequentially. For each digit use
Theorem~\ref{thm:search} and commit any changes immediately.
\item Complete the current step of each active task using its replies.
Collect the resulting publications and assign their identifiers.
\item Construct the batch dictionaries of Theorem~\ref{thm:dictionary}.
Retain a dictionary pointer at each new table and make the publications
available to the next step. Initialize mutable tables on first use.
\end{enumerate}
\item Within each ordinary block, sort its saved labels and merge them
with the surviving group using the original keys. Concatenate the
blocks of each stream in their original block order.
\item Tournament-merge all streams, including the exceptional one,
using the original keys. Emit the two indices of each winning label.
\end{enumerate}
\vspace{3pt}\hrule height .65pt
\end{minipage}
\end{figure}

\begin{proof}[Proof of Theorem~\ref{thm:main}]
The comparison sort handles the small branch, including the empty
input. Consider the large branch. By Theorem~\ref{thm:front} the
sets presented to the sorting algorithm are disjoint and have the
correct internal orders under the integer keys. Lemma~\ref{lem:fork}
applies because both residues are fixed within each group.

\paragraph{Invariant at a batch boundary}
Every immutable table available for reading has the ordered array
specified by the completed tasks. Its dictionary uses the coefficients
and partial sums of its own batch. A physical dictionary is addressed
by the publication serial and the local table number as well as the
cut and the address components of Section~\ref{sec:service}. The
serial for this physical copy is fresh. A separate logical identifier,
obtained by the sequence trie, specifies the mutable preferences,
parities and range winners shared by identical arrays. Thus a fresh
coefficient choice cannot overwrite an earlier dictionary. The site
histories contain exactly the increments from earlier visits, including
visits already answered in the current step.

Initially no nonempty table is available and all histories are empty.
A request in step 4(a) is addressed to an earlier publication, by the
schedule. Theorem~\ref{thm:dictionary} answers all its prefix probes
even when the label was unknown at construction. The algorithm of
Theorem~\ref{thm:search} obtains the exact digit, changes only the
specified histories and preferences, and repairs the affected winners.
After the last digit the returned rank is exact by~\eqref{eq:dir}.
Consequently every state change in step 4(b) agrees with the abstract
sorting algorithm using true ranks. Step 4(c) restores the invariant
for all available tables. This proves the assertion by induction,
without first computing a comparison schedule or an answer sequence.

By Proposition~\ref{prop:controller} the surviving groups are now
sorted. Step 5 restores each block, since its saved labels and
surviving group partition it. The separation of consecutive blocks
in Theorem~\ref{thm:front} gives sorted streams. Step 6 compares
the actual sums and uses the label order on ties. Every label is
emitted exactly once in the required order.

\paragraph{Shared and batch costs}
The initial construction costs \(O(N\ell)\) time. Write \(L_a\)
for the sum of short-table lengths in batch \(a\).
By~\eqref{eq:buildcounts}, \(B^2L_a\le B^2 W\le N\), as required in
Theorem~\ref{thm:dictionary}. The total cost of the dictionaries is
\begin{align*}
 O\left(N+\sum_{a=1}^{s}(1+MD+B^3 L_a)\right)
   &=O\bigl(N+Q^2(1+MD)+B^3W\bigr)\\
   &=O\bigl(N+n^{7/4}w^2\bigr)=O(N).
\end{align*}
Here \(M=2n\), \(Q^2=O(n^{1/8})\), and
\(D=O(n^{5/8}w^2)\). The shared \(MD\) cost occurs once per
batch, irrespective of the number of active groups. This is the
reason for scheduling all groups together.

\paragraph{Search and local sorting costs}
The assumptions on identifiers, table mass and per-label frequency in
Theorem~\ref{thm:search} follow from Proposition~\ref{prop:controller}.
An empty table needs neither publication nor initialization. Combining
\eqref{eq:visits} with~\eqref{eq:search-work} gives total visit cost
\[
 O\!\left(N+Nt\ell(\ell^2+1+w/\ell^2)\right)
             =O(Nw/t).
\]
Indeed \(t^2\le\ell\) and \(\ell^4\le w\). The exponent \(1/2\)
in the saving reflects a balance. Buffer sorting costs
\(O(Nw/t)\) and the range queries contribute \(O(Nwt/\ell)\).
Taking \(t\) within a constant factor of \(\sqrt{\ell}\) makes
these costs comparable. The bound on the number of failures is
over all searches together, so charging a correction does not
introduce a factor for the number of groups or batches.

\paragraph{Restoring the labels and emitting the answer}
Marking and filtering take \(O(N)\) time. Sorting all the saved
lists separately costs at most \(O(n^{7/4}w^2)=O(N)\).
Restoring their blocks takes linear total time. A tournament on
at most \(1+w^{205}\) streams uses \(O(\ell)\) time per output,
including the time to compare the original keys. Its construction
and all \(2N\) index writes are included in \(O(N\ell)\).

Adding the local sorting bound of Proposition~\ref{prop:controller}
yields \(O(N\ell+Nw/t)=O(Nw/t)\). All arrays have polynomial
address ranges, since even the largest numerical values used as
\emph{indices} are bounded products of fixed powers of \(2^w\).
The potentially much larger exact quantities in the projection
and scaling steps are used only for numerical operations. The same
finite algorithm computes its parameters from \(n\) on every input.
Finally \(t=\Theta(\sqrt{\ell})\) and
\(\ell=\Theta(\log\log(n+4))\) as \(n\) grows. This proves the
worst-case bound.
\end{proof}

\begin{corollary}[Unordered inputs and antidiagonals]\label{cor:arbitrary}
Let \(X,Y\) be arbitrary real arrays of length \(n\), possibly with
repetitions. In the time of Theorem~\ref{thm:main} one can sort all
pairs by \((x_i+y_j,i,j)\) with the original indices. Within the same
bound one can produce, for every \(s\), the sorted list of all
\(x_i+y_j\) with \(i+j=s\), with multiplicities and indices.
\end{corollary}

\begin{proof}
The empty case is immediate. Sort each array, recording the list of
original indices of each distinct value. Pad the two strictly
increasing lists of distinct values to length \(n\) by successively
adding one to their last elements. Apply Theorem~\ref{thm:main} and
skip pairs involving padding. Expand each remaining pair of values
into the Cartesian product of its two index lists. These products
partition the \(n^2\) pairs, and the resulting sums are nondecreasing.

Equal sums from different products can interleave in the required
index order. Number the runs of equal sums in one pass, then stably
counting-sort the triples by column, by row and finally by run number.
All three passes together cost \(O(n^2)\). Appending each pair
\((i,j)\) to list \(i+j\) in this order gives the antidiagonals.
\end{proof}

\paragraph{Magnitude and input size}
The bound counts exact field operations. The scalar
in~\eqref{eq:encprobe}, for example, can be arbitrarily large.
The analysis gives no corresponding bit-complexity bound.
The improvement is asymptotic even in the stated model. The choice
\(\ell\ge1152\) requires \(w+1\ge2^{1151}\). Even with a
lower cutoff, the block decomposition would be trivial on ordinary
input sizes.
For instance, if \(n\le 2^{64}\), the residue period \(w^{40}\)
is at least \(n\), so a block with both residues fixed contains at
most one label. The module \code{FiniteScale} verifies this inequality.

\section{Formal verification}\label{sec:formal}

The proof in Lean~4 follows the algorithm at two levels. First it
bounds a sum \(T\) of charges for the stages of the sort. Then it
constructs a sequential execution and bounds its operation count
\(\mathcal R\) by a constant multiple of \(T\). This second step
matters for adaptive searches. A bound on the cost of answering a
given sequence of requests would leave open how to generate that
sequence.

Proposition~\ref{prop:formal} gives the bound on \(T\).
Proposition~\ref{prop:execution} shows that each answer can be
obtained from the current state. Proposition~\ref{prop:run} gives
the execution bound for the whole sort. The formal statements concern
the strictly increasing inputs of Theorem~\ref{thm:main}.
Names in this section are relative to the namespace \code{XYProof}.

\subsection{Stage charges}

An input \(i\) consists of a length and two arrays over a linearly
ordered field with decidable comparison and equality. A proof \(p\)
certifies that both arrays are strictly increasing. The function
\code{StandardRAM.sort} applied to \(i,p\) returns a list and a natural
number \(T(i)\). For large inputs the list results from the online
interaction, restoration and merge. The charge is the sum of the
twelve terms in Table~\ref{tab:charges}. For small inputs the function
returns the reference order with the comparison-sort bound
\(30(w+1)+N(\lambda(N)+6)\).

\begin{proposition}[Stage bound]\label{prop:formal}
For every valid input, including the empty input, the list contains
each label once in increasing lexicographic order of \((x_i+y_j,i,j)\).
Its projection to pairs of natural numbers has length \(N\), and
\begin{equation}\label{eq:formal}
       2N\le T(i),\qquad
       T(i)^2\,\ell\le 8\bigl(C_0(N+1)w\bigr)^2,\qquad
       C_0=72\,000\,000\,000.
\end{equation}
\end{proposition}

The theorem \code{Manuscript.bound} also certifies the sequence of
visits and the storage they use. On large inputs \code{M01.quantitative}
gives \(t T(i)\le C_0 Nw\). On small inputs we have
\(t\le\ell\le1152\), so the comparison-sort bound satisfies the same
inequality with \(N+1\) in place of \(N\). The extra unit covers the
empty input. Squaring and using \(\ell<8t^2\) gives~\eqref{eq:formal}.

\begin{table}[ht]
\centering
\caption{Upper bounds on the twelve stage charges for large inputs.}
\label{tab:charges}
\small
\setlength{\tabcolsep}{4pt}
\renewcommand{\arraystretch}{1.12}
\begin{tabular*}{\linewidth}{@{\extracolsep{\fill}}lll@{}}
\toprule
\textit{Operation} & \textit{Upper bound} & \textit{Lean module}\\
\midrule
Encoding and index & \(17\,600\,250\,000(n+1)^2\) & \code{RawGrid}\\
Grouping and streams & \((49\ell+66\,000)N\) & \code{LaneBudget}\\
Graph codes and positions & \(5\,000N\) & \code{ProjectionBudget}\\
Windows and counters & \(3\,000N\) & \code{WordAccount}\\
Local sorts and routing & \(10\,665Nw/t\) & \code{LocalAccount}\\
Array publication & \(10N\) & \code{BuildAccount}\\
Prefix dictionaries & \(24\,288N\) & \code{BuildAccount}\\
Ordinary visits & \(503\,009\cdot920Nw/t\) & \code{RankVisits}\\
Corrections and histories & \(3\,798N\) & \code{ReplayBudget}\\
Restoring marked labels & \(27N\) & \code{PatchBudget}\\
Tournament merge & \((3\,000\ell+50)N\) & \code{SortingAccount}\\
Emitting pairs & \(2N\) & \code{M01}\\
\bottomrule
\end{tabular*}
\end{table}

\paragraph{How the sequence of visits is determined}
The specification \code{Sort.Correct} requires every pair exactly once
and in strict order by its full key. In \code{Interaction.program} a
batch of requests is followed by a continuation that takes the returned
ranks as arguments. The function \code{Online.play} passes the updated
state from each request to the next. Theorem \code{StandardRAM.history}
identifies the resulting requests with those used in the counting
argument. In particular, that argument supplies no advice to the
algorithm.

Some charges in Table~\ref{tab:charges} count events such as visits.
Others bound a whole stage. For instance, \code{RawGrid.charged}
includes the construction of the comparison records. Its proof accounts
separately for generating the omission list and preparing the sorted
records from which the encoder starts. In the search stage,
\code{MeasuredSearch} counts the probes of the learned lists and the
fallback search. The module \code{CertifiedVisits} relates these
counts to the requests of the outer algorithm.

\subsection{Executing the sequence of visits}

The theorem \code{QueryExecution.audited} shows that each visit
leaves a store from which the next visit can proceed.
Write \(I,P,V_0,F_0\) for the respective charges for the index, prefix
dictionaries, ordinary visits and corrections, before applying the upper
bounds in Table~\ref{tab:charges}.

\begin{proposition}[Execution of the searches]\label{prop:execution}
On the large branch there is an index computation of charge
\(I'\le I\) with the following property. For every policy that selects
an earlier matching publication at each nonempty lookup, the digit
visits admit an execution in their prescribed order, starting with
this index and empty histories. Each visit supplies the rank used by
the controller. Let \(C\) be the charge of this execution, including
first use of the mutable tables, and \(P'\) the remaining publication
charge. Then
\[
                         P'+C\le P+V_0+F_0 .
\]
In particular, replacing \(I,P,V_0,F_0\) by \(I',P',C,0\) does not
increase the bound in~\eqref{eq:formal}.
\end{proposition}

\begin{proof}
The module \code{AccessOrder} records the successive digit requests
of \code{Online.play}. For each array read they occur in decreasing
order of digit height. The returned accumulator determines the next
address. Projecting this sequence to the array and digit addresses
gives exactly the sequence specified by the true ranks. The trace is
used for induction and need not be materialized.

The induction invariant consists of the difference index, both site
histories, the set of initialized tables, and the labels, heights and
current preferences of each of those tables. A single flag at the
logical identifier tests membership in the set. The identifier
computed from earlier publications agrees with that in the full
trace. The routines in \code{CachePool} and \code{ReadCore} separate
the label arrays, the height records and the mutable tables of distinct
identifiers. Choosing another copy of an array can change the batch
pointer without changing any of these ranges.

At a nonempty table, \code{DirectReader} uses two site snapshots,
the batch partial sums and a sparse entry. Its charge is 133 units
per probe and its packed address is below \(2^{292w}\).
The lemma \code{SparseCells.serve} realizes the sparse entry using
only earlier publications. The reverse array may initially contain
arbitrary words. A read must validate the key in the dense array.
Each publication has a fresh serial, so installing it preserves all
earlier tables. A splitter incurs three writes per cut. There are at
most \(B\) cuts per table, hence at most \(3BW\le3N\) writes in all,
even counting repeated addresses. The handle is fixed before the
cut is given. The probe agrees with \code{PublishedReader} on every
permitted cut.

The adaptive height searches supply the interval for the winner
routine. Its output register selects
the labels used to find a differing digit. The endpoint tests either
return the rank or signal a failure. In the latter case the rank
search leaves the parent endpoints in their registers, so the repair
uses the same probe. The cache update preserves every other table,
and both site histories are available at the next visit.
The module \code{SharedQueries} composes these transitions on one
store, with a separate array of first-use flags.

For the accounting, charge each initialized table once to a publication
of that table. The proof in \code{SetupBill} includes the writes of
the splitter labels and leaves the adjacency computation for every
physical publication in \(P'\). Each ordinary visit pays for its
measured search and a fixed allowance for control and argument loads.
A failed prediction also draws on the increase in the history charge.
More precisely, \code{ReadPath.fixed} leaves 253 units per visit
after the prefix probes, height searches, winner and fork. At most 190 pay for the endpoint tests, 19 cover update costs beyond the
history increment, and 44 remain for the caller. Summing over
consecutive visits cancels all intermediate history charges. This
gives the displayed inequality in \code{QueryExecution.record}.
\end{proof}

\subsection{From the stage bound to the execution bound}

The relation \code{EndToEnd.Run} records the input, initial workspace,
ordered labels, emitted pairs and operation count. A run includes
witnesses for the intermediate stores and for the local bounds used
at each stage. We first construct such a run and then bound the cost
of every run satisfying the relation.

\begin{proposition}[Execution bound]\label{prop:run}
For every valid input \(i\) and every initial scratch memory there
exists a certified execution. Every such execution emits all \(N\)
index pairs exactly once in increasing lexicographic order of
\((x_i+y_j,i,j)\). With \(D_0=5\,210\,000\), its operation count satisfies
\begin{equation}\label{eq:run}
  \mathcal R\le D_0 T(i),\qquad
  \mathcal R^2\ell\le 8\bigl(D_0 C_0(N+1)w\bigr)^2.
\end{equation}
\end{proposition}

\begin{proof}
On the large branch, \code{MeasuredRAM.prepare} constructs the index
and the stores used for projections. The ordered groups supplied to the
controller are those produced by the stream construction. The controller
can therefore start with these groups and empty logical dictionaries,
even when the underlying memory contains arbitrary words.

For the choice of publication in Proposition~\ref{prop:execution}, use
the first occurrence of the requested array. The implementation reads
the labels in reverse order and traverses a sparse trie with a pair of
indices on each edge. This is a variant of the binary trie in
Section~\ref{sec:controller}. A terminal identifies the first occurrence,
and each publication stores this identifier in its own header. Thus if
the sequence of published arrays is \(A,B,A\), with \(A\ne B\), the
third header selects both the dictionary and the coefficient batch of
the first publication. Reading the header raises the probe cost from
133 to 139 units, within the allowance of \(1\,000\ell\).

The induction in \code{OnePass.actual} serves the requests of each
step using the current store, then installs the next batch once.
The proof in \code{DispatchProof} identifies each reply with the
value in the return register, including the value after a correction.
Consequently the controller makes the prescribed sequence of requests.
Restoration and merging give the order in
Proposition~\ref{prop:formal}. This constructs the large-branch
witness in \code{MeasuredRAM.execute}.

For any such execution, \code{Frame.total} bounds the cost through
the tournament merge by \(5\,200\,000\,T(i)\). The bound includes
the work of the controller, publication and all visits. The comparison
sort on the small branch satisfies the same estimate.
The final pass writes the two indices of each label at a total cost of
\(1+6N\) units. Together with initialization, this adds at most
\(10\,000\,T(i)\) by \code{EndToEnd.setup}. This proves the first
inequality in~\eqref{eq:run}. The second follows from~\eqref{eq:formal}.
\end{proof}

The statements \code{EndToEnd.quantitative} and \code{EndToEnd.uniform}
give the finite and asymptotic bounds. In particular, for any fixed
positive integers \(k,d\), a single threshold suffices for
\(dk\mathcal R<Nw\) over all fields, inputs, initial workspaces and
certified executions. The factor \(k\) permits a fixed change of units.

\paragraph{Cost conventions}
The proof counts the operations of Section~\ref{sec:model}.
A fixed-size record has a bounded number of fields. An indexed
update overwrites one cell, a subarray view stores a pointer and
a length, and a queue can splice a linked list in constant time given
its endpoints. The analysis uses the usual bounds for deterministic
selection, sorting, union by size and tournament updates. Some search
routines also have instruction-level proofs. The time needed to evaluate
a Lean definition and the compilation of the whole algorithm into a
single instruction sequence are outside the scope of the theorem.

The primitive search routines use \(50w\)-bit words. The dictionary
uses the larger fixed word size allowed in the model. Boolean operations
on bounded words can be implemented with the listed arithmetic
operations. Tabulate each operation on pairs of \(w\)-bit integers
using their low digits and the entry for the two quotients by two.
There are \(2^{2w}=O(N+1)\) entries. Splitting a \(Cw\)-bit word
into \(C\) digits gives constant time per query.

\paragraph{Proof archive}
The companion archive, \archiveinfo, includes the proof sources,
build instructions for Lean~4.36.0 and verification logs. The main
theorems depend only on propositional extensionality, classical
choice and quotient soundness as axioms. The archive also records
checks of the exported proof terms by four additional checkers.

\Needspace{14\baselineskip}
\section*{Acknowledgments}
I thank Astra~6.3 for key ideas in the algorithm and its analysis,
for formalizing the proof in Lean, and for editing the manuscript.
I used OpenAI Codex for literature searches, proof development and
verification. I take responsibility for the results and their presentation.

\end{document}